\documentclass{article}
\usepackage{graphicx} 
\usepackage{color}
\usepackage{subcaption}
\usepackage{amsmath}
\usepackage{amssymb}
\usepackage{changepage}
\usepackage{booktabs}   
\usepackage{arydshln}

\allowdisplaybreaks[4] 

\usepackage[colorlinks,linkcolor=black,anchorcolor=black,citecolor=black,urlcolor=black]{hyperref}

\usepackage[
  backend=biber,          
  style=numeric-comp,     
  sorting=none,           
  giveninits=true,
  maxnames=3,             
  minnames=1,
  terseinits=true,
  doi=true,               
  url=false,
  isbn=false,
]{biblatex}

\DeclareNameAlias{author}{family-given}

\DeclareFieldFormat{pages}{\mkfirstpage{#1}}

\DeclareFieldFormat[article]{volume}{\textbf{#1}}

\DefineBibliographyStrings{english}{
  andothers = {\mkbibemph{et\addabbrvspace al}}
}

\DeclareBibliographyDriver{article}{%
  \printnames{author}%
  \setunit{\addspace}%
  \printfield{year}%
  \setunit{\addspace}
  \printfield{journaltitle}%
  \setunit{\addspace}%
  \printfield{volume}%
  \setunit{\addspace}%
  \printfield{pages}%
}

\DeclareBibliographyDriver{book}{
    \printnames{author}
    \setunit{\addspace}%
    \printfield{year}%
    \newunit
    \printfield[emph]{title}
    \newunit
    \printlist{publisher}
}

\DeclareBibliographyDriver{misc}{%
  \printnames{author}%
  \setunit{\addspace}%
  \printfield{year}%
  \setunit{\addspace}%
    \printfield{eprint}%
}

\usepackage{authblk}
\usepackage{cleveref}
\usepackage{mathrsfs}
\usepackage{CJKutf8}
\usepackage[ruled,linesnumbered,noline]{algorithm2e}
\usepackage[%
    a4paper,
    left=4.cm,
    right=4.cm,
    top=3cm,
    bottom=3cm,
    headheight=15pt,
    footskip=1cm,
    includehead
]{geometry}

\title{Exact collision-invariant reduction and semi-analytical propagation of the full linearized Fokker--Planck operator}

\author[1]{Jian Wang}
\author[1,*]{Lei Ye}
\author[1,2]{Yefeng Yu}
\author[3]{Yang Chen}

\affil[1]{Institute of Plasma Physics, Hefei Institutes of Physical Science, Chinese Academy of Sciences, Hefei 230031, People's Republic of China}
\affil[2]{University of Science and Technology of China, Hefei 230026, People's Republic of China}
\affil[3]{Center for Integrated Plasma Studies, University of Colorado, Boulder, Colorado 80309, USA}

\affil[*]{E-mail of corresponding author: lye@ipp.ac.cn}

\date{}

\begin{document}

\maketitle

\begin{abstract}
An exact collision-invariant reduction of the full linearized Fokker--Planck operator is developed for collision dynamics in magnetically confined plasmas. In a Legendre--Laguerre spectral representation, the independently conserved particle numbers, total parallel momentum, and total energy are separated analytically from the relative flows, relative temperature perturbations, and higher-order velocity-space structures that undergo collisional relaxation. The resulting two-species formulation preserves these invariants by construction while retaining the full test- and field-particle coupling. For fixed reference Maxwellians, the reduced collision dynamics can be propagated semi-analytically through a matrix exponential, including the affine contributions arising from unequal reference temperatures. This propagator is exact in time for the spectrally discretized collision system and eliminates the collision-frequency-based stability restriction of explicit integration. Electron--ion relaxation tests confirm that the method accurately reproduces momentum and energy exchange across widely separated collisional time scales, without requiring the collision step to resolve the fastest relaxation modes. A Spitzer--H\"arm benchmark shows close quantitative agreement with reference parallel transport coefficients and preserves Onsager symmetry to machine precision. The formulation provides a conservative and accurate treatment of collisional relaxation, offering a promising approach for kinetic simulations of fusion plasmas.
\end{abstract}



\section{Introduction}

~~~~Coulomb collisions play a fundamental role in the kinetic description of magnetically confined plasmas. In the hot plasma core, the collision rate is typically low, but collisions remain important for interspecies momentum and energy exchange, electrical conductivity, neoclassical transport, the bootstrap current, and the relaxation of non-Maxwellian velocity-space structures. Toward the cooler plasma edge and scrape-off layer, collisional effects often become more pronounced. An accurate treatment of collisions is therefore required in both neoclassical and gyrokinetic calculations, particularly when kinetic electrons, multiple ion species, or impurities are retained \cite{Abel_2008,Barnes_2009,Sugama_2009,Mollen_2015}.

For perturbations around Maxwellian backgrounds, the linearized Fokker--Planck operator provides a systematic description of collisional relaxation and interspecies exchange. The full linearized Fokker--Planck operator has been employed in neoclassical transport codes such as NEO \cite{Belli_2008,Belli_2012} and SFINCS \cite{Landreman_2014}. Conservative model collision operators are also widely used in gyrokinetic turbulence simulations. The GS2 implementation combines pitch-angle scattering and energy diffusion with conserving field-particle terms \cite{Abel_2008,Barnes_2009}, while multispecies Sugama-type operators \cite{Sugama_2009} have been employed in CGYRO \cite{Belli_2017}, GENE \cite{Crandall_2020}, GKV \cite{Nakata_2015,Maeyama_2019} and NLT \cite{Liao_2026}. Particle-based simulations have likewise developed conserving linearized collision models and nonlinear Fokker--Planck--Landau operators for strongly non-Maxwellian edge plasmas \cite{Ku_2009,Hager_2016}. These developments highlight the importance of retaining realistic collision physics across different kinetic descriptions of fusion plasmas.

A fundamental property of Coulomb collisions is the conservation of particle number, momentum, and energy. The particle number of each species is conserved independently, whereas momentum and energy can be exchanged between species while their total values remain unchanged. These conservation laws can be preserved by appropriately constructed collision operators and conservative numerical discretizations \cite{Nakata_2015,Taitano_2015,Hager_2016}. However, the conserved quantities and the relaxing degrees of freedom play fundamentally different roles in collisional dynamics. The former represent non-relaxing collective properties of the plasma, while relative flows, relative temperature perturbations, and higher-order velocity-space distortions evolve through collisions. In a linearized description, the conservation laws give rise to zero eigenvalues of the collision operator, while the non-conserved degrees of freedom govern the collisional evolution. Separating these two components therefore provides a physically natural way to distinguish collective conservation from collisional relaxation.

A further challenge arises from the widely separated collisional time scales of electrons and ions. Collisions may relax certain velocity-space structures much faster than the macroscopic kinetic or transport processes of interest. Explicit collision updates can therefore impose restrictive time steps, while implicit schemes may introduce appreciable temporal errors when the collision step exceeds the fastest relaxation time \cite{Taitano_2015,Maeyama_2019}. From a physical perspective, the challenge is to preserve the collective collision invariants while accurately following the slower relaxation dynamics without numerically resolving every rapidly damped mode. The separation of conserved and relaxing degrees of freedom, combined with an appropriate treatment of the collisional evolution, provides a natural approach to addressing these two challenges.

Analytical spectral representations of the linearized collision operator provide a suitable framework for this purpose. Closed expressions for the linearized operator and its velocity moments have been derived for arbitrary mass and temperature ratios \cite{Ji_2006}, and Laguerre representations have been developed for the field-particle contribution \cite{Nishimura_2015}. Hermite--Laguerre moment formulations have also been developed for nonlinear and linearized gyrokinetic collision operators \cite{Jorge_2019,Frei_2021}. In these spectral representations, the collision invariants are directly associated with low-order velocity-space moments, providing a convenient basis for separating the conserved and non-conserved degrees of freedom. For fixed background parameters, the resulting finite-dimensional collision matrices also allow semi-analytical time propagation through a matrix exponential, thereby avoiding the explicit stability restriction associated with the fastest collisional modes. Exact temporal propagation has previously been demonstrated for a reduced energy-diffusion component of the linearized Fokker--Planck operator \cite{Wilkening_2015,Wilkening_Cerfon_2015}. An eigenfunction expansion is likewise applied to follow the relaxation of test particles with Coulomb collisions and wave-particle diffusion \cite{Shizgal_2020}. These developments motivate the combination of exact collision-invariant reduction and semi-analytical propagation for the full linearized Coulomb collision operator.

In this work, an exact collision-invariant reduction is developed for the full linearized Fokker--Planck collision operator describing collisional dynamics in magnetized plasmas. In a Legendre--Laguerre spectral representation, the independently conserved particle numbers, total parallel momentum, and total energy are identified analytically and separated from the dynamically relaxing degrees of freedom in a two-species system. The reduced system retains the full test- and field-particle coupling while evolving only the relative flows, relative temperature perturbations, and higher-order velocity-space structures. The conserved quantities enter the reduced dynamics only through their fixed initial values, so that conservation is embedded directly in the reduced formulation. For fixed reference Maxwellians, the remaining collision dynamics can be propagated semi-analytically using a matrix exponential, without the collision-frequency-based stability restriction of explicit time integration. The formulation also accommodates unequal-temperature reference Maxwellians, for which the conserved coordinates contribute time-independent affine terms to the reduced evolution. Electron--ion relaxation tests confirm that the semi-analytical propagator accurately reproduces momentum and energy exchange without requiring the collision step to resolve the fastest relaxation modes. A classical Spitzer--H\"arm benchmark further demonstrates the accuracy of the parallel transport response and the preservation of Onsager symmetry.

The remainder of the paper is organized as follows. Section~2 introduces the Legendre--Laguerre spectral representation of the full linearized Fokker--Planck operator. Section~3 presents the exact reduction of collision invariants and the semi-analytical propagation of the reduced dynamics. Section~4 examines collisional relaxation and parallel transport benchmarks, and Sec.~5 summarizes the main conclusions.

\section{Spectral representation of the full linearized collision dynamics}

~~~~Coulomb collisions redistribute particles in velocity space through collisional drag and diffusion, while mediating momentum and energy exchange between different species. In kinetic descriptions of magnetically confined plasmas, the collision operator must therefore describe both the relaxation of velocity-space perturbations and the interspecies coupling associated with these exchanges. The Fokker–Planck collision operator describing the collisional effect of species $b$ on species $a$ can be written in the Rosenbluth potential form
\begin{align}
    C(F_a,F_b) &= \Gamma_{ab}\nabla_{\boldsymbol v}\cdot\left[\mu_{ab}F_a\nabla_{\boldsymbol v}\phi_b-\nabla_{\boldsymbol v}\nabla_{\boldsymbol v}\psi_b\cdot\nabla_{\boldsymbol v}F_a\right], \label{eq:1.1}\\
    \Gamma_{ab} &= \frac{e_a^2e_b^2\ln\Lambda}{\epsilon_0^2m_a^2}, \qquad \mu_{ab}=\frac{m_a}{m_b}, \label{eq:1.2}
\end{align}
where $F_s$, $e_s$, and $m_s$ denote the distribution function, charge, and mass of species $s$, respectively. $\epsilon_0$ is the vacuum permittivity, and the Coulomb logarithm $\ln\Lambda$ is assumed to be constant for all collision pairs. The Rosenbluth potentials associated with species $b$ satisfy
\begin{align}
    \nabla_{\boldsymbol v}^2\phi_b &= F_b, \label{eq:2.1}\\
    \nabla_{\boldsymbol v}^2\psi_b &= \phi_b. \label{eq:2.2}
\end{align}

For small perturbations around prescribed Maxwellian backgrounds, the distribution function is decomposed as $F_s=F_{s0}+f_s$ with $f_{s} \ll F_{s0}$, where $F_{s0}$ is the reference distribution and $f_s$ is the perturbation. The full linearized collision operator is then given by
\begin{equation}
    C^{\mathrm{L}}(F_a,F_b) = C(f_{a},F_{b0})+C(F_{a0},f_{b}),
    \label{eq:3}
\end{equation}
where $C(f_{a},F_{b0})$ and $C(F_{a0},f_{b})$ are referred to as the test particle and field particle components, respectively. 

We next specify the velocity-space representation of the distribution functions. The time-independent background distribution $F_{s0}$ is assumed to be Maxwellian 
\begin{equation}
    F_{s0}=\frac{n_{s0}}{\pi^{3/2}v_{s,\mathrm{th}}^3}\exp(-x_s^2), \qquad x_s=\frac{v}{v_{s,\mathrm{th}}}, \qquad v_{s,\mathrm{th}}=\sqrt{\frac{2T_{s0}}{m_s}},
\label{eq:4}
\end{equation}
where $n_{s0}$, $v_{s,\mathrm{th}}$ and $T_{s0}$ are the reference particle number density, thermal speed and temperature, and $x_s$ denotes the normalized speed. The present formulation describes the linearized evolution of perturbations about these fixed reference distributions. In particular, for unequal reference temperatures, the zeroth-order contribution $C(F_{a0},F_{b0})$ is not included, so the collisional evolution of the prescribed backgrounds themselves is not considered. 
For the gyrophase-independent perturbation $f_{s}$, the remaining velocity-space dependence is described by the normalized speed $x_s$ and the cosine of the pitch angle $\lambda = \frac{v_{\parallel}}{v}$, with the parallel direction defined along the magnetic field. The perturbation is then expanded in Legendre polynomials of $\lambda$ and generalized Laguerre polynomials of the squared normalized speed $x_s^2$, namely
\begin{equation}
    f_{s} =\frac{n_{s0}}{\pi^{\frac{3}{2}}v_{s,\text{th}}^3}\exp(-x_s^2) \sum_{l=0}^{N_l} P_l(\lambda)\sum_{m=0}^{N_m}\hat{f}_{s,lm}(t)L_m^{k(l)+\frac{1}{2}}(x_s^2)x_s^{k(l)},
    \label{eq:5}
\end{equation}
where $N_l$ and $N_m$ are the truncation orders and $\hat f_{s,lm}(t)$ are the time-dependent  spectral coefficients. The index $k(l)$ specifies the radial polynomial basis. The conventional Sonine basis corresponds to $k(l)=l$, while the Laguerre-$(1/2+3/2)$ basis introduced by Belli and Candy \cite{Belli_2012} corresponds to $k(0)=0$ and $k(l)=1$ for $l>0$. The general $l$-dependent notation $k=k(l)$ is retained in the following discussion. 

We now consider the collision-only evolution generated by the full linearized operator, which can be incorporated into the complete kinetic equation through operator splitting. The full linearized collision dynamics of $F_a$ can be written as  
\begin{equation}
    \frac{\partial F_a}{\partial t}  = \frac{\partial f_{a}}{\partial t} = \sum_b C^{\text{L}}(F_a,F_b) 
     = \sum_b \left[C(f_{a},F_{b0})+ C(F_{a0},f_{b})\right].
    \label{eq:6}
\end{equation}
Projecting eq.\eqref{eq:6} onto the $(l,m)$ spectral basis $P_l(\lambda)L_m^{k+\frac{1}{2}}(x_a^2)x_a^k$ yields the evolution equation for the corresponding spectral coefficient $\hat{f}_{a,lm}$, namely
\begin{align}
    & \frac{\partial \hat{f}_{a,lm}}{\partial t} = \frac{\pi^{\frac{3}{2}}v_{a,\text{th}}^3}{n_{a0}}\frac{(2l+1)m!}{\Gamma(m+k+\frac{3}{2})}\sum_b \int_{-1}^{1} \text{d}\lambda \int_{0}^{\infty} \text{d} x_a \nonumber \\
    &\left[C(f_{a},F_{b0})+ C(F_{a0},f_{b})\right]P_l(\lambda)L_m^{k+\frac{1}{2}}(x_a^2)x_a^{k+2},\label{eq:7}
\end{align}
where $\Gamma(\cdot)$ denotes the gamma function. Eq.\eqref{eq:7} involves two projected collision integrals corresponding to the test particle and field particle components. The projection of the test particle term $C(f_{a},F_{b0})$ can be expressed as linear combinations of the spectral coefficients of species $a$ with the same Legendre index $l$ ($\hat{f}_{a,lm'},m'=0,...,N_m$), while the projection of the field particle term ($C(F_{a0},f_{b})$) is a linear combination of the corresponding coefficients of species $b$ ($\hat{f}_{b,lm'},m'=0,...,N_m$). Consequently, the full linearized collision dynamics decouples into independent systems for each Legendre order $l=0,...,N_l$. Defining $\hat{\boldsymbol f}_s^l=(\hat f_{s,l0},\hat f_{s,l1},\ldots,\hat f_{s,lN_m})^{\mathrm T}$, the projected collision equation for species $a$ can then be written as
\begin{equation}
    \frac{\partial\hat{\boldsymbol f}_a^l}{\partial t}=\sum_b\nu_{ab}\left[\widetilde {\boldsymbol{C}}_{\mathrm T}^l(c_{ab},\mu_{ab}) \cdot \hat{\boldsymbol f}_a^l+\widetilde {\boldsymbol{C}}_{\mathrm F}^l(c_{ab},\mu_{ab}) \cdot \hat{\boldsymbol f}_b^l\right], \qquad l=0,\ldots,N_l,
    \label{eq:8.1}
\end{equation}
where
\begin{equation}
    \nu_{ab}=\frac{n_{b0}\Gamma_{ab}}{\pi^{3/2}v_{b,\mathrm{th}}^3}, \qquad c_{ab}=\frac{v_{a,\mathrm{th}}}{v_{b,\mathrm{th}}}, \qquad \mu_{ab}=\frac{m_a}{m_b}.
    \label{eq:8.2}
\end{equation}
Here, $\widetilde{\boldsymbol{C}}_{\mathrm T}^l$ and $\widetilde{\boldsymbol{C}}_{\mathrm F}^l$ denote the projected test-particle and field-particle collision matrices, respectively. For fixed spectral parameters $l$, $k$ and $N_m$, their dependence on the species parameters enters only through the thermal speed ratio $c_{ab}$ and the mass ratio $\mu_{ab}$. Their explicit matrix elements are provided in Appendix A. 

\section{Exact reduction of collision invariants and semi-analytical propagation}

~~~~Full linearized collisions conserve the particle number of each species independently, while parallel momentum and energy are exchanged between species but conserved for the entire system. In this section, we examine how the above collision invariants can be analytically reduced in the spectral formulation derived in eq.\eqref{eq:8.1}, and how the corresponding semi-analytical propagation of the reduced system can be derived using a matrix exponential. For simplicity, we consider a two-species system consisting of species $a$ and $b$, with their thermal speed ratio and mass ratio simply denoted by $c = v_{a,\text{th}}/v_{b,\text{th}}$ and $\mu = m_a/m_b$, respectively. 

We first normalize the physical parameters by basic quantities: a reference mass  $m_{\text{ref}}$, the elementary charge $e$, a reference number density $n_{\text{ref}}$, and a reference speed $v_{\text{ref}}$. The associated reference collision time is then defined as 
\begin{equation}
    t_{\text{ref}} = \frac{\pi^{\frac{3}{2}}\epsilon_0^2m_{\text{ref}}^2v_{\text{ref}}^3}{n_{\text{ref}}e^4\ln \Lambda},
    \label{eq:9}
\end{equation}
and its inverse $\nu_{\text{ref}} = t_{\text{ref}}^{-1}$ defines the reference collision frequency. Replacing $m_s$, $e_s$, $n_{s0}$, $v_{s,\text{th}}$ by $m_s/m_{\text{ref}}$, $Z_s = e_s/e$, $n_{s0}/n_{\text{ref}}$, $v_{s,\text{th}}/v_{\text{ref}}$ with $s \in \{a,b\}$ and $t$ by $t/t_{\text{ref}}$ gives the normalized $l\text{th}$ order evolution equation for the complete two-species system
\begin{align}
    \frac{\partial \hat{\boldsymbol{f}}^l}{\partial t} & = \boldsymbol{L}^l \hat{\boldsymbol{f}}^l,\qquad l=0,...,N_l, \label{eq:10.1} \\
    \hat{\boldsymbol{f}}^l  & = \begin{pmatrix} \hat{\boldsymbol{f}}_a^l \\ \hat{\boldsymbol{f}}_b^l \end{pmatrix} ,\qquad \boldsymbol{L}^l  = 
    \begin{bmatrix}
        \boldsymbol{L}_{aa}^l & \boldsymbol{L}_{ab}^l \\
        \boldsymbol{L}_{ba}^l & \boldsymbol{L}_{bb}^l
    \end{bmatrix}, \label{eq:10.2}
\end{align}
with the specific expressions of each $(N_m+1)\times(N_m+1)$ matrix block $\boldsymbol{L}_{ss'}^l$ given by
\begin{align}
    \boldsymbol{L}_{aa}^l & = \alpha_{aa}[\widetilde{\boldsymbol{C}}_{\text{F}}^l(1,1)+\widetilde{\boldsymbol{C}}_{\text{T}}^l(1,1)]+\alpha_{ab}\widetilde{\boldsymbol{C}}_{\text{T}}^l(c,\mu), \label{eq:10.3} \\
    \boldsymbol{L}_{ab}^l & = \alpha_{ab}\widetilde{\boldsymbol{C}}_{\text{F}}^l(c,\mu), \label{eq:10.4} \\
    \boldsymbol{L}_{ba}^l & = \alpha_{ba}\widetilde{\boldsymbol{C}}_{\text{F}}^l(\frac{1}{c},\frac{1}{\mu}), \label{eq:10.5} \\
    \boldsymbol{L}_{bb}^l & = \alpha_{bb}[\widetilde{\boldsymbol{C}}_{\text{F}}^l(1,1)+\widetilde{\boldsymbol{C}}_{\text{T}}^l(1,1)]+\alpha_{ba}\widetilde{\boldsymbol{C}}_{\text{T}}^l(\frac{1}{c},\frac{1}{\mu}), \label{eq:10.6} \\
\end{align}
where
\begin{equation}
    \alpha_{ss'}  = \frac{n_{s'0}Z_s^2Z_{s'}^2}{m_s^2v_{{s'},\text{th}}^3},\qquad s,s'\in \{a,b\}.
    \label{eq:10.7}
\end{equation}
For fixed reference Maxwellians and physical parameters, these matrices are time-independent.

\subsection{Exact reduction of collision invariants}

~~~~To identify the conservation structure of the evolution system in eq.\eqref{eq:10.1}, we first establish the relations between the collision invariants and the corresponding spectral coefficients. Since the reference Maxwellians $F_{s0}$ remain fixed during the collision step, the perturbations of particle number, parallel momentum, and kinetic energy are solely determined by $f_s$. Let $\delta n_s$, $\delta p_{s\parallel}$ and $\delta E_s$ denote the perturbations in the particle number, parallel momentum and kinetic energy, respectively. Their expressions follow directly from the spectral expansion in eq.\eqref{eq:5}
\begin{align}
    \delta n_s & = \int f_{s} \text{d}^3 v = n_{s0} \hat{f}_{s,00} \label{eq:11.1} \\
    \delta p_{s\parallel} & = \int m_sv_{\parallel}f_{s} \text{d}^3 v=\frac{1}{2}n_{s0} m_s v_{s,\text{th}}\hat{f}_{s,10} \label{eq:11.2} \\
    \delta E_s & = \int \frac{1}{2}m_sv^2f_{s} \text{d}^3 v=\frac{3}{4}n_{s0} m_s v_{s,\text{th}}^2\left(\hat{f}_{s,00}-\hat{f}_{s, 01}\right) \label{eq:11.3}
\end{align}
These relations demonstrate that, in the Legendre–Laguerre spectral representation, the velocity moments of the collision invariants are entirely determined by three low-order spectral coefficients $\hat{f}_{s,00}$, $\hat{f}_{s,10}$ and $\hat{f}_{s,01}$. This property holds for both the conventional Sonine basis and the Laguerre-$(1/2+3/2)$ basis, for which $k(0)=0$ and $k(1)=1$. Obviously, the particle number and kinetic energy moments are contained in the $l=0$ sector, whereas the parallel-momentum moment is contained in the $l=1$ sector, and only these two Legendre sectors require invariant reduction. In the following, we exploit the above relations to analytically eliminate the associated conserved degrees of freedom from the full spectral evolution system in eq.\eqref{eq:10.1}. 

We first consider the reduction of the spectral coefficients $\hat{f}_{s,00}$ associated with particle number according to eq.\eqref{eq:11.1}. Because full linearized collisions do not change the particle number of either species, the corresponding  coefficients remain constant
\begin{equation}
    \hat f_{a,00}(t)=\hat f_{a,00}(0), \qquad \hat f_{b,00}(t)=\hat f_{b,00}(0).
    \label{eq:12}
\end{equation} 
These two conserved coordinates can therefore be removed from the dynamical variables. The remaining $l=0$ coefficients satisfy
\begin{equation}
    \frac{\partial\bar{\boldsymbol f}^{\,0}}{\partial t}=\bar{\boldsymbol{L}}^0\bar{\boldsymbol f}^{\,0}+\mathscr N_0\bar{\boldsymbol r}_N,\qquad \mathscr N_0=\hat f_{a,00}(0)+\hat f_{b,00}(0), \qquad \bar{\boldsymbol r}_N \propto (\mu - c^{-2}).
    \label{eq:13.1}
\end{equation}
where
\begin{equation}
    \bar{\boldsymbol f}^{\,0}=\begin{pmatrix}\hat{\boldsymbol f}_{a,0h}\\ \hat{\boldsymbol f}_{b,0h}\end{pmatrix}, \qquad h=(1,\ldots,N_m).
    \label{eq:13.2}
\end{equation}
Here, $\bar{\boldsymbol{L}}^0$ is the reduced collision matrix after removal of the two particle number coordinates, and the residual vector $\bar{\boldsymbol r}_N$ is proportional to the unequal-temperature coefficient $(\mu - c^{-2})$. Their explicit expressions, as well as the specific derivations of eq.\eqref{eq:13.1}, are provided in Appendix B. The degrees of freedom associated with particle number have been completely eliminated in eq.\eqref{eq:13.1}. Specifically, the relevant spectral coefficients $\hat{f}_{s,00}$ enter the unequal-temperature residual only through their initial values $\mathscr N_0$, while the coefficients themselves no longer participate in the evolution process. Particle number conservation is therefore guaranteed by the reduced structure of the system. 

We next consider the reduction of the total parallel momentum. Unlike particle number, which is conserved independently for each species, parallel momentum can be exchanged between species through collisions, while the total parallel momentum remains conserved. This allows the two $(l,m)=(1,0)$ spectral coefficients to be transformed into a conserved total parallel momentum coordinate $p$ and an evolving relative flow coordinate $\Delta u$, namely
\begin{align}
    p & = c\mu n_{a0}\hat f_{a,10}+n_{b0}\hat f_{b,10}\propto(\delta p_{a\parallel}+\delta p_{b\parallel}), \label{eq:14.1}\\
    \Delta u & = -c\hat{f}_{a,10}+\hat{f}_{b,10}\propto(\delta u_{b \parallel} - \delta u_{a \parallel}), \delta u_{s\parallel} = \frac{\delta p_{s\parallel}}{n_{s0}m_s}. \label{eq:14.2}
\end{align}
$p$ is proportional to the total parallel momentum perturbation of the entire system, whereas $\Delta u$ measures the relative parallel flow perturbation between the two species. In these transformed coordinates, the $l=1$ spectral evolution becomes
\begin{equation}
    \frac{\partial}{\partial t}\begin{pmatrix}p\\ \widetilde{\boldsymbol f}^{\,1}\end{pmatrix}=
    \begin{bmatrix}0 & \boldsymbol 0\\ \widetilde{\boldsymbol r}_p & \widetilde {\boldsymbol{L}}^1\end{bmatrix}
    \begin{pmatrix}p\\ \widetilde{\boldsymbol f}^{\,1}\end{pmatrix}, \qquad \widetilde{\boldsymbol{r}}_p \propto(\mu-c^{-2}),
\label{eq:15.1}
\end{equation}
with
\begin{equation}
    \widetilde{\boldsymbol f}^{\,1}=\begin{pmatrix}\hat{\boldsymbol f}_{a,1h}\\ \Delta u\\ \hat{\boldsymbol f}_{b,1h}\end{pmatrix}.
    \label{eq:15.2}
\end{equation}
The vanishing first row follows from the momentum conservation of the full linearized collision operator. Consequently, we have $\partial p/\partial t=0$ and $p(t) = p(0) = \mathscr{P}_0$, and the conserved total momentum coordinate $p$ can be eliminated exactly. The remaining evolution equation is
\begin{equation}
    \frac{\partial\widetilde{\boldsymbol f}^{\,1}}{\partial t}=\widetilde {\boldsymbol{L}}^1\widetilde{\boldsymbol f}^{\,1}+\mathscr{P}_0\widetilde{\boldsymbol r}_p,\qquad \widetilde{\boldsymbol{r}}_p \propto(\mu-c^{-2}),
    \label{eq:16}
\end{equation}
with the expressions for the reduced evolution matrix $\widetilde{\boldsymbol L}^{\,1}$ and the unequal-temperature residual $\widetilde{\boldsymbol{r}}_p$, and the specific derivations of eq.\eqref{eq:16} given in appendix B. Eq.\eqref{eq:16} is the final reduced form of the $l=1$ spectral evolution system. Compared with the full $l=1$ equation in eq.\eqref{eq:10.1}, one dynamical degree of freedom, corresponding to the conserved total parallel momentum perturbation, has been exactly reduced. The conserved variable $p$ enters the reduced system only through its initial value $\mathscr{P}_0$ and no longer participates in the time evolution. The remaining spectral coefficients, together with the relative parallel flow variable $\Delta u$, continue to evolve dynamically. Total parallel momentum conservation is therefore guaranteed by the structure of the reduced system.  

We next apply the same procedure to the reduction of the total energy. After particle number conservation has been taken into account in eq.\eqref{eq:13.1}, the temperature perturbation $\delta T_s$ and the corresponding reduced energy perturbation $\delta W_s$ that depends only on the $(0,1)$ coefficients can be expressed as
\begin{align}
    \delta T_s & = -\frac{1}{2}m_s v_{s,\text{th}}^2\hat{f}_{s,01} = -T_{s0}\hat{f}_{s,01}, \label{eq:17.1}\\
    \delta W_s & = \delta E_s - \frac{3}{4}\delta n_s m_s v_{s,\text{th}}^2   = \frac{3}{2}n_{s0}\delta T_s.
    \label{eq:17.2}
\end{align}
Conservation of $\delta W_a+\delta W_b$ is then equivalent to conservation of the total kinetic energy perturbation. Similarly, the conserved total energy coordinate $W$ and the relative temperature coordinate $\Delta T$ are introduced as follows
\begin{align}
    W &= c^2\mu n_{a0}\hat f_{a,01}+n_{b0}\hat f_{b,01}\propto(\delta W_a+\delta W_b), \label{eq:18.1}\\
    \Delta T &= -\hat f_{a,01}+\hat f_{b,01}=\frac{\delta T_a}{T_{a0}}-\frac{\delta T_b}{T_{b0}}. \label{eq:18.2}
\end{align}
Here, $W$ represents the dimensionless total energy coordinate after removal of the contributions of particle number, while $\Delta T$ denotes the difference in the normalized temperature perturbations of the two species. The transformed $l=0$ system takes the form
\begin{equation}
    \frac{\partial}{\partial t}\begin{pmatrix}W\\ \widetilde{\boldsymbol f}^{\,0}\end{pmatrix}=
    \begin{bmatrix}0 & \boldsymbol 0\\ \widetilde{\boldsymbol r}_W & \widetilde{\boldsymbol{L}}^0\end{bmatrix}
    \begin{pmatrix}W\\ \widetilde{\boldsymbol f}^{\,0}\end{pmatrix}
    +\mathscr N_0\begin{pmatrix}0\\ \widetilde{\boldsymbol r}_N\end{pmatrix}, \qquad \widetilde{\boldsymbol r}_N,\widetilde{\boldsymbol r}_W \propto(\mu-c^{-2}),
    \label{eq:19.1}
\end{equation}
where
\begin{equation}
    \widetilde{\boldsymbol f}^{\,0}=\begin{pmatrix}\hat{\boldsymbol f}_{a,0q}\\ \Delta T\\ \hat{\boldsymbol f}_{b,0q}\end{pmatrix}, \qquad q=(2,\ldots,N_m).
    \label{eq:19.2}
\end{equation}
The total energy conservation corresponds to the vanishing first row, ensuring that $\partial W/\partial t=0$ and $W(t)=W(0)=\mathscr{W}_0$. Removing this conserved coordinate gives
\begin{equation}
    \frac{\partial\widetilde{\boldsymbol f}^{\,0}}{\partial t}=\widetilde{\boldsymbol{L}}^0\widetilde{\boldsymbol f}^{\,0}+\mathscr N_0\widetilde{\boldsymbol r}_N+\mathscr W_0\widetilde{\boldsymbol r}_W, \qquad \widetilde{\boldsymbol r}_N,\widetilde{\boldsymbol r}_W \propto(\mu-c^{-2}),
    \label{eq:20}
\end{equation}
The reduced evolution matrix $\widetilde{\boldsymbol{L}}^0$ and unequal temperature residual vectors $\widetilde{\boldsymbol r}_N,\widetilde{\boldsymbol r}_W$ in eq.\eqref{eq:20} are derived explicitly in Appendix B. Eq.\eqref{eq:20} is the final reduced form of the $l=0$ spectral evolution system. Compared with the particle-number-reduced $l=0$ system in eq.\eqref{eq:13.1}, eq.\eqref{eq:20} contains one fewer dynamical degree of freedom related to the conserved total kinetic energy perturbation. The conserved quantities enter the reduced evolution only as time-independent constants through their initial values $\mathscr{N}_0$ and $\mathscr{W}_0$. The remaining higher-order spectral coefficients and the relative temperature perturbation $\Delta T$ continue to evolve dynamically. Total energy conservation is therefore built directly into the structure of the reduced $l=0$ system. 

The reduction thus separates four conserved coordinates from the collision dynamics of the two-species system: the particle number of each species, the total parallel momentum, and the total kinetic energy. The remaining degrees of freedom include the relative flow, relative temperature perturbations, and higher-order velocity-space structures. An important feature of this formulation is that the collision invariants are excluded from the numerical time evolution and retained at their initial values. Their conservation is therefore guaranteed by the reduced formulation itself, independently of the time-integration scheme and the collision step size. The original species moments are reconstructed from the conserved coordinates and the evolving reduced variables, with conservation preserved up to round-off errors.


\subsection{Semi-analytical propagation of collision dynamics}

~~~~The invariant-reduced formulation provides a direct description of the full linearized collision evolution of the dynamical degrees of freedom. The reduced $l=0$ and $l=1$ systems, together with the unreduced $l\geq2$ evolutions, can therefore be expressed in the generic affine linear form as
\begin{equation}
    \frac{\partial\hat{\boldsymbol f}}{\partial t}=\boldsymbol{L}\hat{\boldsymbol f}+\boldsymbol{R}.
    \label{eq:21}
\end{equation}
For fixed truncation orders $N_m$ and $N_l$, the evolution matrices $\boldsymbol{L}$ depend only on the normalized physical parameters, namely the number densities $n_{s0}$, masses $m_s$, charge numbers $Z_s$ and thermal speeds $v_{s,\text{th}}$. The residual vectors $\boldsymbol{R}$ are proportional to the unequal-temperature coefficient $(\mu - c^{-2})$, and also rely on the initial values of the eliminated collision invariants. Both $\boldsymbol{L}$ and $\boldsymbol{R}$ are time-independent during one collision step.      

Physically, the collision-only dynamics is expected to relax toward a steady state. For numerical integration, it is also desirable that the collision time step be free from collision-frequency-based stability restriction. For the affine linear system in eq.\eqref{eq:21}, the corresponding property is in fact asymptotic stability, which requires that the analytical solution converge to a unique steady state $\hat{\boldsymbol{f}}(\infty)$ for any initial condition $\hat{\boldsymbol{f}}(0)$ as $t \to \infty$. This property holds if and only if $\boldsymbol{L}$ is a Hurwitz matrix, i.e., all eigenvalues of $\boldsymbol{L}$ have strictly negative real parts. In this case, $\boldsymbol{L}$ is non-singular, and the analytical solution of eq.\eqref{eq:21} and its stationary limit are given by
\begin{align}
    \hat{\boldsymbol{f}}(t) &  = \exp(\boldsymbol{L}t) \cdot [\hat{\boldsymbol{f}}(0)+\boldsymbol{L}^{-1}\boldsymbol{R}]-\boldsymbol{L}^{-1}\boldsymbol{R}, \label{eq:22.1} \\
    \hat{\boldsymbol{f}}(\infty) & = -\boldsymbol{L}^{-1}\boldsymbol{R}. \label{eq:22.2}
\end{align}
Applying the above analytical solution over one time step $\Delta t$ yields the semi-analytical one-step propagation
\begin{equation}
    \hat{\boldsymbol{f}}(t_{n+1})  = \exp(\boldsymbol{L}\Delta t)\cdot[\hat{\boldsymbol{f}}(t_n)+\boldsymbol{L}^{-1}\boldsymbol{R}]-\boldsymbol{L}^{-1}\boldsymbol{R}.
    \label{eq:23}
\end{equation}
This explicit collision update strictly preserves the conservation laws by the construction of the reduced system. Moreover, it is unconditionally stable once $\boldsymbol{L}$ are Hurwitz, since the eigenvalues of the amplification matrices $\exp(\boldsymbol{L}\Delta t)$ lie strictly inside the unit circle in the complex plane for arbitrary $\Delta t>0$ in this case. Consequently, no collision-frequency-based stability restriction is imposed on the time step. In a complete kinetic calculation, any remaining time step restrictions arise from other dynamical terms or accuracy requirements of the operator-splitting procedure, rather than from the stability of the collision update itself. Since $\boldsymbol{L}$ depends only on the normalized physical parameters, its Hurwitz property can be assessed independently. In the next section, we examine this property over a wide range of typical physical parameters.

When the two species possess the same background temperature, namely $\mu c^2=1$ and $T_{a0}=T_{b0}$, the full linearized collision operator is self-adjoint and satisfies the linearized H theorem \cite{Sugama_2009}. After the collision invariants have been removed, the reduced evolution matrices $\boldsymbol{L}$ have strictly negative real eigenvalues, as shown in Appendix C. In addition, the unequal-temperature affine terms $\boldsymbol{R}$ vanish, and all non-conserved perturbations decay to zero as $t\to \infty$. In particular, $\Delta u\rightarrow0$ implies that the two species approach the same parallel velocity, while $\Delta T\rightarrow0$ implies that their final temperature perturbations become equal. The resulting asymptotic state is therefore consistent with the expected collision relaxation behavior.

\section{Collisional relaxation and parallel transport benchmarks }

~~~~In this section, numerical verifications and experiments are performed to evaluate the reduced spectral formulation and the semi-analytical propagation developed in section 3. We first examine the spectral representation of velocity-space perturbations. The subsequent electron--ion relaxation tests examine the evolution of momentum and energy exchange over widely separated collision time scales. Finally, the Spitzer--H\"arm problem provides an independent benchmark of the parallel transport response and Onsager symmetry. For simplicity, the Sonine basis $k(l) = l$ is consistently utilized as the Laguerre basis. Throughout this section, electron is chosen as the reference particle, and the normalized quantities introduced in section 3 are accordingly defined in terms of the corresponding electron parameters.

Since the collision invariants are analytically separated from the evolving variables and retained at their initial values, their conservation is enforced by construction rather than relying on the accuracy of the temporal discretization. The numerical benchmarks presented below therefore focus on the accuracy of the reduced collision dynamics, including interspecies momentum and energy exchange, spectral  convergence, and the treatment of widely separated relaxation time scales. 

\subsection{Spectral representation of the initial perturbations}

~~~~An accurate spectral representation of the initial velocity-space perturbations is essential for resolving the subsequent collisional relaxation. In this subsection, we examine the dependence of the Legendre--Laguerre representation on the truncation orders $N_l$ and $N_m$. Since this problem is independent of the particle species, the species subscript $s$ is omitted throughout this subsection.

Following Section 2, the initial distribution is decomposed as $F_{\mathrm{init}}=F_0+f_{\mathrm{init}}$, where $F_0$ is the time-independent Maxwellian background. As a representative initial condition, we consider  the initial full distribution function $F_{\text{init}}$  as a drifting Maxwellian
\begin{align}
    F_{\text{init}} & = \frac{n_{0}}{\pi^{\frac{3}{2}}v_{\text{init}}^3}\exp\left(-\frac{(v\lambda-u_{\text{init}})^2+v^2(1-\lambda^2)}{v_{\text{init}}^2}\right) \nonumber \\
    & = \frac{n_{0}}{{\pi^{\frac{3}{2}}v_{\text{th}}^3}}r^{-3}\exp \left(-\frac{x^2-2\lambda x\eta +\eta^2}{r^2}\right), \label{eq:24.1} \\
    x & = \frac{v}{v_{\text{th}}},\qquad r=\frac{v_{\text{init}}}{v_{\text{th}}},\qquad \eta = \frac{u_{\text{init}}}{v_{\text{th}}}, \label{eq:24.2}
\end{align}
where $v_{\text{init}}$ and $u_{\text{init}}$ denote the initial thermal speed and parallel drift velocity, respectively. The dimensionless parameter $r$ characterizes the change in thermal width, whereas $\eta$ describes the parallel drift relative to the reference thermal speed. The initial perturbation $f_{\text{init}}$ and its corresponding $(l,m)$ initial spectral coefficient $\hat{f}_{lm}^{\text{init}}$ are therefore given by
\begin{align}
    & f_{\text{init}} = F_{\text{init}} - F_0 = \frac{n_{0}}{{\pi^{\frac{3}{2}}v_{\text{th}}^3}} \left[r^{-3}\exp \left(-\frac{x^2-2\lambda x\eta +\eta^2}{r^2}\right) -  \exp(-x^2)\right],\label{eq:25.1} \\
    & \hat{f}_{lm}^{\text{init}}  = \frac{\sqrt{\pi}}{2} \frac{(2l+1)m!}{\Gamma(l+\frac{3}{2})}\eta^l r^{k-l} \nonumber \\
    & \sum_{j=0}^m (-1)^j \frac{\Gamma(j+\frac{k+l+3}{2})}{j!(m-j)!\Gamma(j+k+\frac{3}{2})} \ _1F_1\left(\frac{l-k}{2}-j;l+\frac{3}{2};-\frac{\eta^2}{r^2}\right) r^{2j} -\delta_{l,0}\delta_{m,0},
    \label{eq:25.2}
\end{align}
where $k=k(l)$, ${}_1F_1$ is the confluent hypergeometric function of the first kind, and $\delta_{i,j}$ is the Kronecker delta. 

The accuracy of the truncated spectral representation is evaluated by reconstructing the initial distribution from its spectral coefficients and comparing it with the prescribed drifting Maxwellian. The relative reconstruction error is defined as
\begin{align}
    \epsilon & = \left[ {\frac{\sum_{i,j}|F_{\text{init}}^{\text{num}}(\lambda_i,x_{j})-F_{\text{init}}^{\text{exact}}(\lambda_i,x_{j})|^2}{\sum_{i,j}|F_{\text{init}}^{\text{exact}}(\lambda_i,x_{j})|^2}} \right]^{\frac{1}{2}},
    \label{eq:26.1} \\
    i & = 0,...,N_{\lambda},\qquad j = 0,...,N_{x},\qquad \lambda_i = -1 + \frac{2}{N_{\lambda}} \cdot i,\qquad x_{j} = \frac{x_{\max}}{N_{x}}\cdot j. \label{eq:26.2}
\end{align}

\begin{figure}[htbp]
\centering
\begin{subfigure}[b]{0.495\textwidth}
\includegraphics[width=\textwidth]{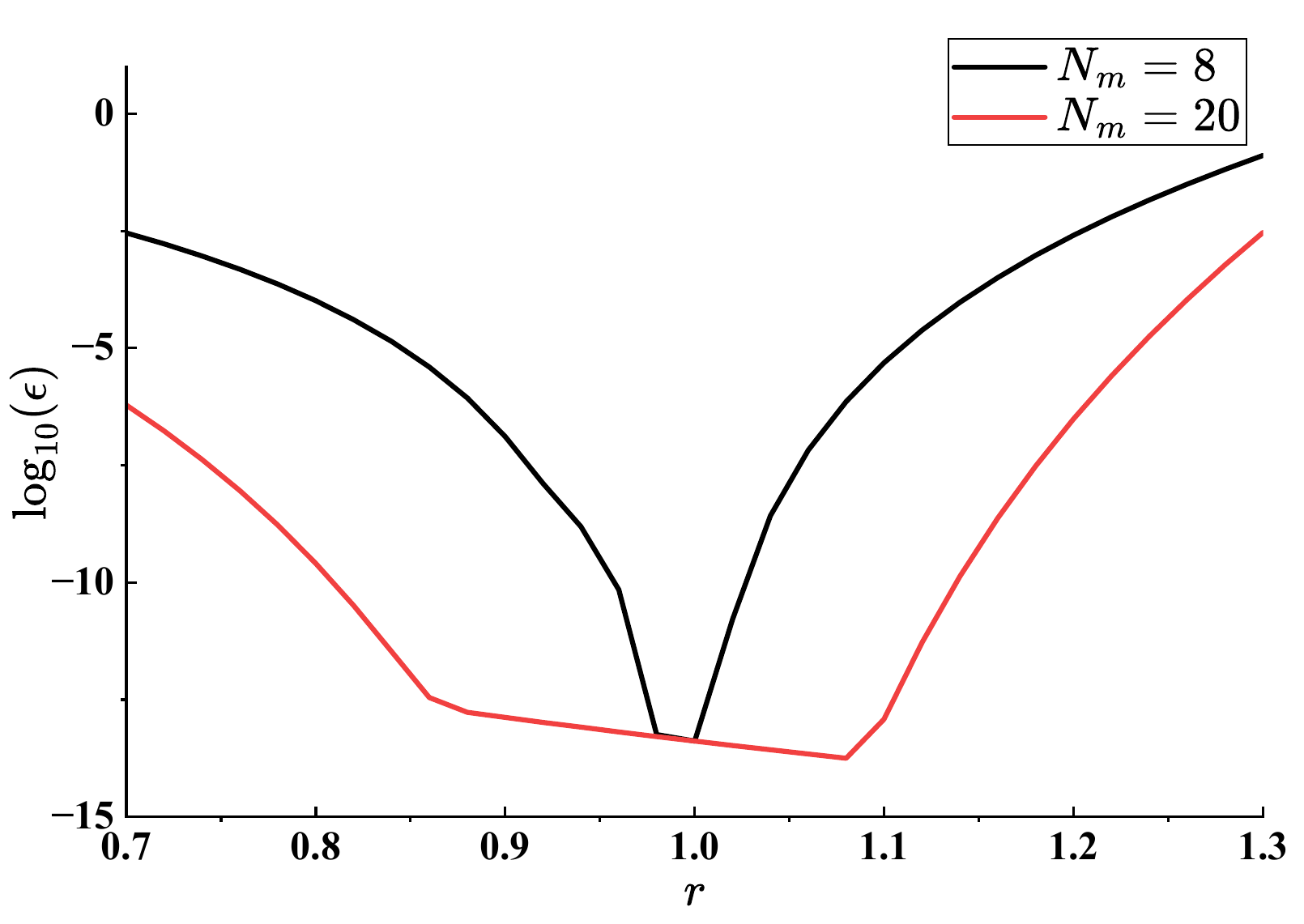}
\caption{$N_l=10$, $\eta=-0.2$}
\label{fig:1.1}
\end{subfigure}
\hfill
\begin{subfigure}[b]{0.495\textwidth}
\includegraphics[width=\textwidth]{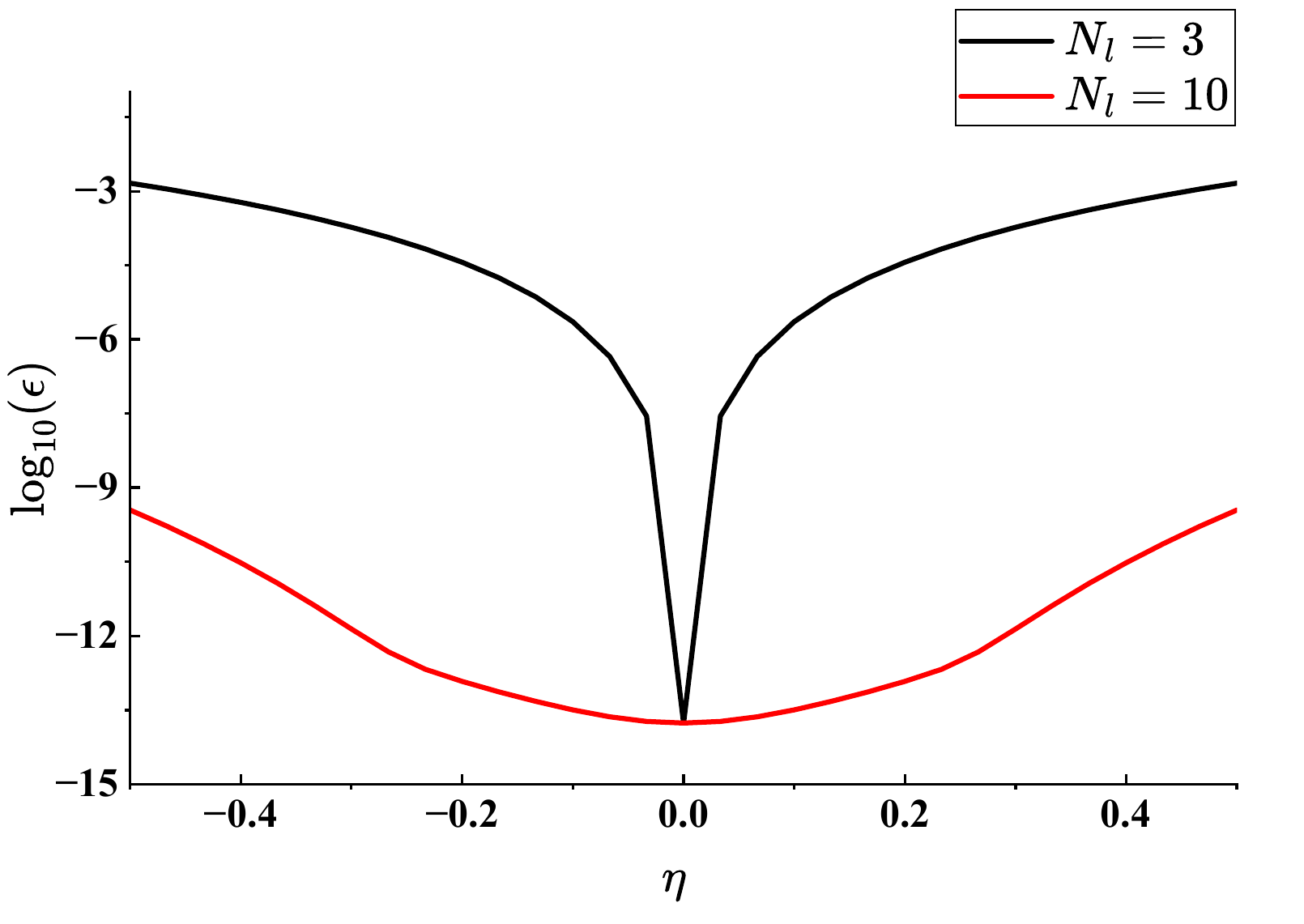}
\caption{$N_m=20$, $r=1.1$}
\label{fig:1.2}
\end{subfigure}
\caption{Spectral reconstruction of the initial drifting Maxwellian. (a) Dependence of the reconstruction error on the thermal-speed ratio $r$ for $N_m=8$ (black) and $N_m=20$ (red). (b) Dependence on the normalized parallel drift $\eta$ for $N_l=3$ (black) and $N_l=10$ (red). The vertical axes show $\log_{10}\epsilon$.}
\label{fig:1}
\end{figure}

The comparison is performed on a uniform grid over $(\lambda,x)\in[-1,1]\times[0,10]$, with $N_{\lambda} = 100$, $N_x = 200$ and $x_{\max} = 10$. Figure~\ref{fig:1} shows how the spectral resolution affects the reconstruction of the initial distribution. With $N_l=10$ and $\eta=-0.2$ fixed, figure~\ref{fig:1.1} shows the reconstruction errors as functions of $r\in[0.7,1.3]$ for different Laguerre truncation orders $N_m$. As $r$ deviates from unity, the difference between the initial and reference thermal speeds becomes more pronounced, and higher Laguerre orders $N_m$ are required to represent the resulting speed-space structure. Similarly, figure~\ref{fig:1.2} compares the reconstruction errors for different Legendre truncation orders $N_l$, with $N_m=20$ and $r=1.1$ fixed. As $|\eta|$ increases, the angular dependence becomes more pronounced, which is resolved more accurately by increasing the Legendre truncation order $N_l$. Generally, the reconstruction errors decrease with increasing spectral resolution. The truncation orders are therefore set to $N_l=10$ and $N_m=20$ in the numerical tests of subsections 4.2 and 4.3.

\subsection{Collisional relaxation spectrum}

~~~~As discussed in section 3, the Hurwitz property of the reduced evolution matrices $\boldsymbol{L}$ ensures the unconditional stability of the semi-analytical collision update, and is therefore essential for removing the collision-frequency-based stability restriction. In this subsection, the Hurwitz property of $\boldsymbol{L}$ is examined over representative electron--ion systems with different mass, charge, and reference temperature ratios. For the fixed two-species system, the spectral abscissa of $\boldsymbol{L}$ is defined as
\begin{equation}
    \alpha(\boldsymbol{L}) \triangleq \max_j (\text{Re}\ \lambda_j).
    \label{eq:26}
\end{equation}
where $\lambda_j$ are the eigenvalues of the reduced $l=0$ and $l=1$ matrices or the unreduced $l\geq2$ matrices. A negative spectral abscissa indicates that $\boldsymbol{L}$ are Hurwitz, thus the semi-analytical propagation is unconditionally stable. 

\renewcommand{\arraystretch}{1.5}
\begin{table}[htbp]
    \centering
    \begin{tabular}{cccc}
        \toprule
        Species $s$ & Normalized density $n_{s0}$ & Charge number $Z_s$ & Normalized mass $m_s$ \\
        \midrule
        $e$                  & $1.0$   & $-1.0$ & $1.0$ \\
        \hdashline
        $p$                      & $1.0$   & $1.0$  & $1836.15267343$ \\
        $\text{D}^{+}$         & $1.0$   & $1.0$  & $3670.482967655$ \\
        $\text{T}^{+}$         & $1.0$   & $1.0$  & $5496.92153551$ \\
        $^{12}\text{C}^{6+}$   & $1/6$   & $6.0$  & $21868.66385121$ \\
        $^{184}\text{W}^{50+}$ & $0.02$  & $50.0$ & $335322.0340142$ \\
        \bottomrule
    \end{tabular}
    \caption{Normalized physical parameters of the quasi-neutral particle systems.}
    \label{tab:1}
\end{table}
\renewcommand{\arraystretch}{1}

\begin{figure}[htbp]
    \centering
    \includegraphics[width=1.0\textwidth]{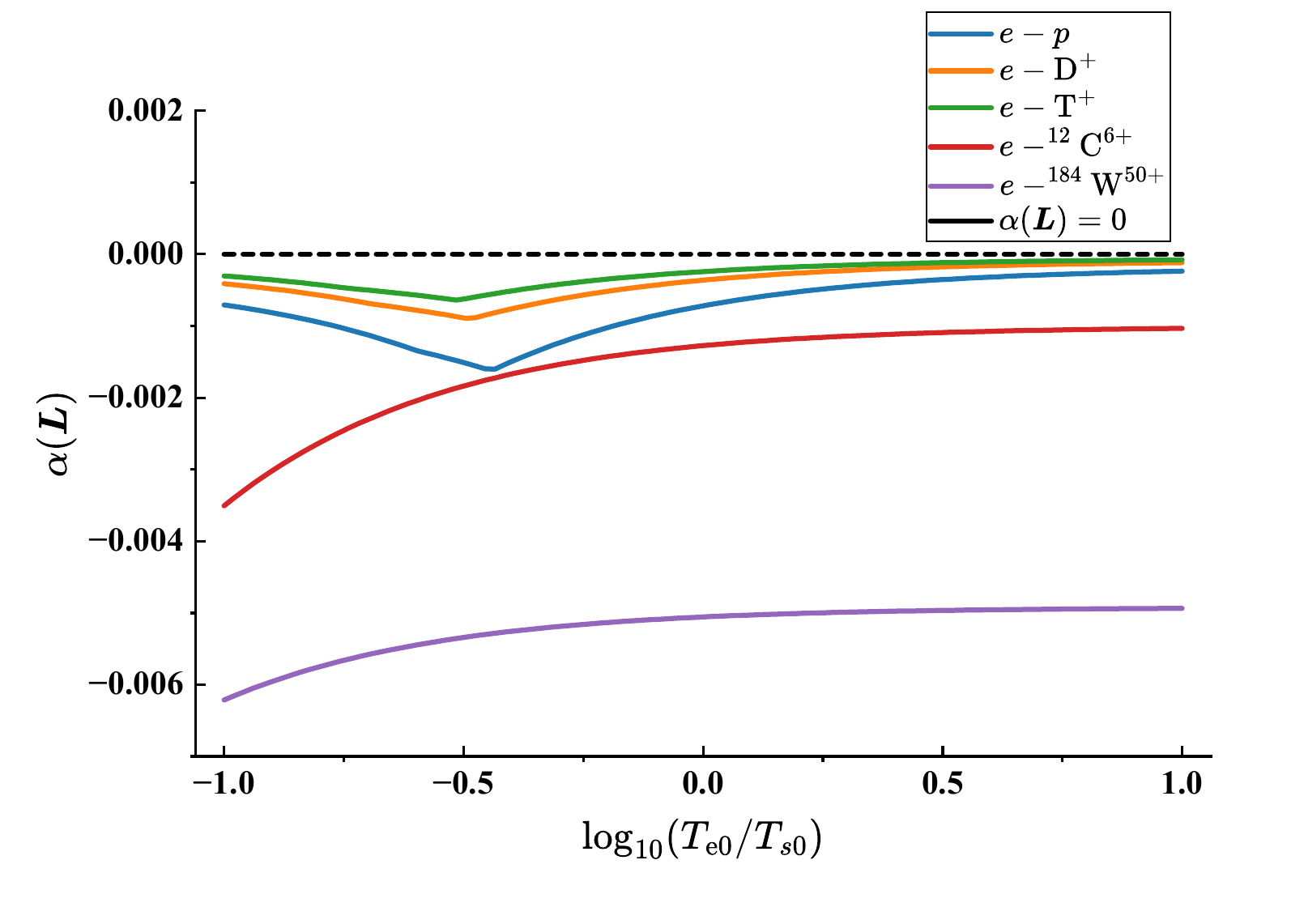}
    \caption{Spectral abscissa $\alpha(\boldsymbol{L})$ of the evolution matrices $\boldsymbol{L}$ for five representative electron--ion systems as a function of the reference temperature ratio $T_{\text{e}0}/T_{s0}$. The truncation orders are $N_l=10$ and $N_m=20$.}
    \label{fig:2}
\end{figure}

Specifically, we consider quasi-neutral two-species systems consisting of electrons and one of five representative ion species: protons, deuterium, tritium, carbon, and tungsten. The specific normalized physical parameters are listed in table~\ref{tab:1}. The electron thermal speed is fixed at $v_{e,\text{th}}= 1.0$. For a given ion species $s$ and a prescribed temperature ratio $T_{\text{e}0}/T_{s0}$, the ion thermal speed is determined from
\begin{equation}
    v_{s,\text{th}} =\frac{1}{\sqrt{m_s(T_{\text{e}0}/T_{s0})}},
    \label{eq:27}
\end{equation}
where the electron mass has been normalized to unity. Together with the remaining system parameters listed in table~\ref{tab:1}, this completely determines the evolution matrices $\boldsymbol{L}$ and the corresponding value of $\alpha(\boldsymbol{L})$. Figure~\ref{fig:2} shows that the spectral abscissa remains negative for all five electron--ion systems throughout the investigated temperature ratio range $T_{\text{e}0}/T_{s0}\in[0.1,10.0]$. Consequently, for these representative quasi-neutral tokamak species pairs over typical temperature ratio range, the semi-analytical collision update in eq.\eqref{eq:23} is unconditionally stable, and can therefore be applied without collisional restriction on the time step $\Delta t$.

\subsection{Electron--ion momentum and energy relaxation }

~~~~In this subsection, we examine the collisional exchange of parallel momentum and energy between electrons and ions. The simultaneous relaxation of their temperature and parallel flow provides a direct test of the semi-analytical propagator, particularly when the characteristic relaxation times are widely separated. The normalized physical parameters of the electron-ion system are identical to those of the electron-proton system listed in the first two rows of table~\ref{tab:1}, namely, $n_{\text{e}0}=n_{\text{i}0}=1.0$, $Z_{\text{e}}=-1.0$, $Z_{\text{i}}=1.0$, $m_{\text{e}}=1.0$, and $m_{\text{i}}=1836.15267343$. The reduced collision dynamics eq.\eqref{eq:21} is evolved using the invariant-reduced semi-analytical propagator eq.\eqref{eq:23}. For comparison, the explicit fourth-order Runge-Kutta method (RK4) and implicit Crank-Nicolson method are applied to the unreduced spectral equations eq.\eqref{eq:10.1}. The reduced matrix-exponential solution in eq.\eqref{eq:22.1} is used as the analytical reference.

We first consider the equal background temperature case, namely $T_{\text{e}0} = T_{\text{i}0} =1.0$. The corresponding background thermal speeds are $v_{\text{e,th}} \approx 1.414$ and $v_{\text{i,th}} \approx 0.033$. The initial distribution functions $F_{s,\text{init}}$ are taken to be drifting Maxwellians as defined in eq.\eqref{eq:24.1} and eq.\eqref{eq:24.2}, with the dimensionless parameters $r_s$ and $\eta_s$ set to $r_\text{i} = 0.9$, $r_\text{e} = 1.1$, $\eta_\text{i}=-0.1$ and $\eta_\text{e} = 0.1$. Accordingly, the initial temperatures are $T_{\text{i},\text{init}}=0.81$ and $T_{\text{e},\text{init}}=1.21$, while the corresponding parallel drift velocities are $u_{\text{i},\text{init}}\approx-0.0033$ and $u_{\text{e},\text{init}}\approx0.1414$. These parameter choices introduce sufficiently small deviations from the background Maxwellians, allowing the simultaneous relaxation of temperature and parallel flow to be investigated within the full linearized collision framework. The initial perturbations are then obtained as $f_{s,\text{init}}=F_{s,\text{init}}-F_{s0}$ according to eq.\eqref{eq:25.1}. The corresponding initial spectral coefficients are then calculated by eq.\eqref{eq:25.2}, after which the various time integration schemes are applied to advance the collision dynamics.

\begin{figure}[htbp]
\centering
\begin{subfigure}[b]{0.495\textwidth}
\includegraphics[width=\textwidth]{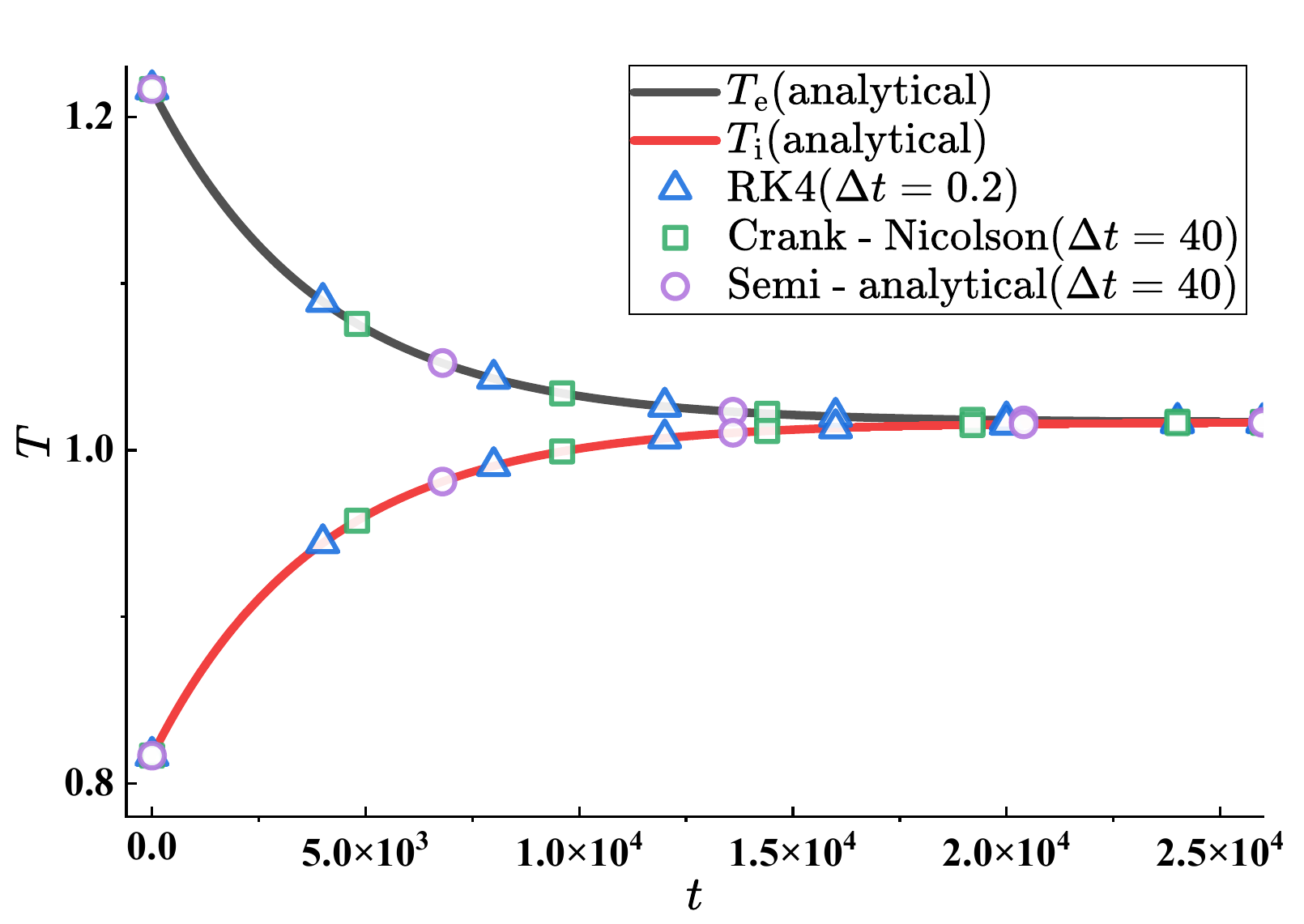}
\caption{Temperature relaxation}
\label{fig:3.1}
\end{subfigure}
\hfill
\begin{subfigure}[b]{0.495\textwidth}
\includegraphics[width=\textwidth]{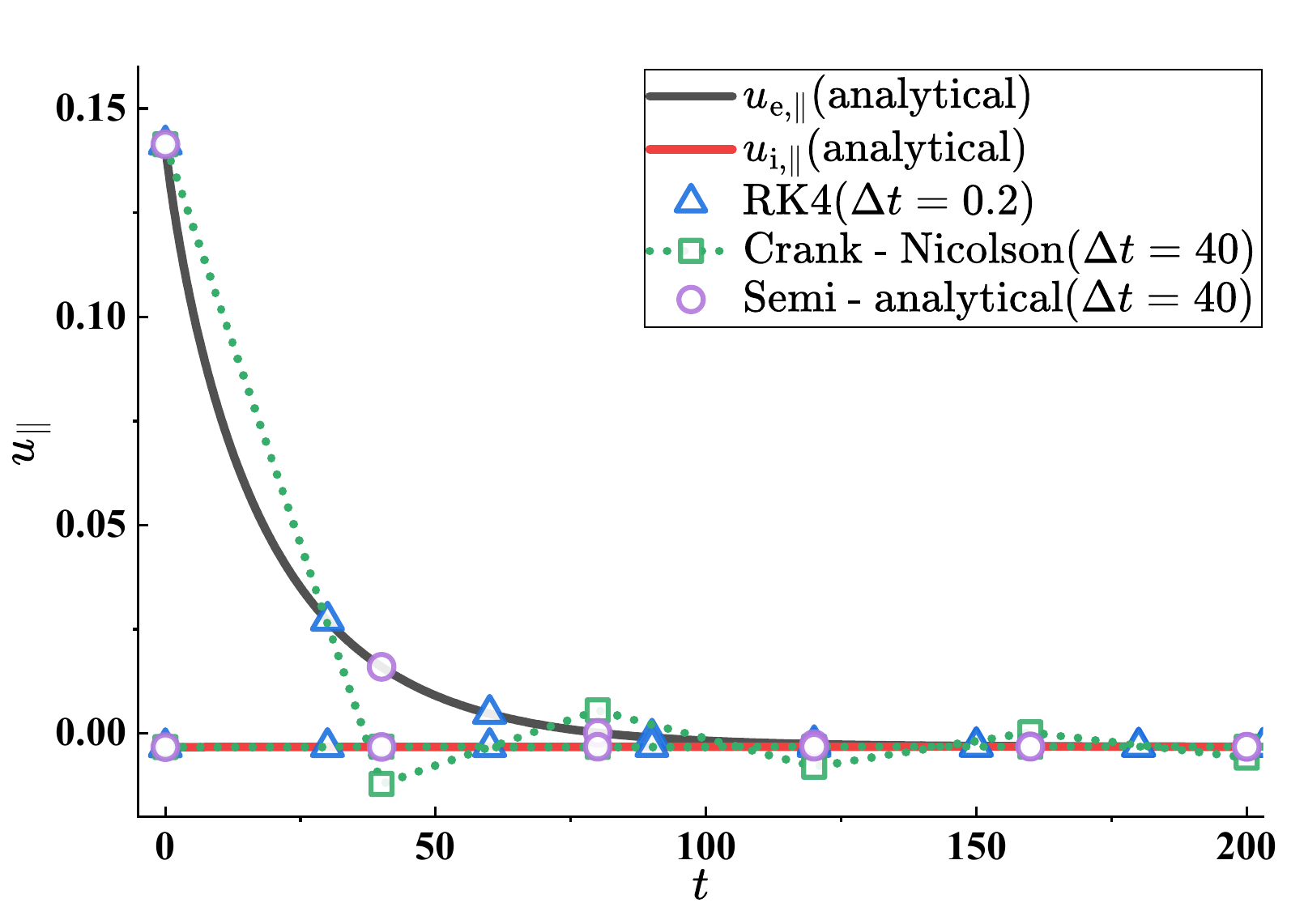}
\caption{Parallel flow relaxation}
\label{fig:3.2}
\end{subfigure}
\caption{Collisional relaxation of electron and ion temperatures (a) and parallel flows (b) for equal-temperature reference Maxwellians. The black and red solid curves denote the reference solutions for electrons and ions, respectively. Symbols show RK4 ($\Delta t=0.2$, blue triangles), Crank-Nicolson ($\Delta t=40$, green squares), and semi-analytical propagation ($\Delta t=40$, purple circles).}
\label{fig:3}
\end{figure}

The resulting temperature and parallel flow evolutions of the two species are shown in figure~\ref{fig:3}. The RK4 solution closely follows the reference when a sufficiently small collision step $\Delta t=0.2$ is used, owing to its fourth-order accuracy. However, its stability limit for the present system is approximately $\Delta t \lesssim 0.32$, which substantially limits the time step that can be employed. The implicit Crank-Nicolson method remains stable with the much larger step $\Delta t=40$ and reproduces the temperature evolution reasonably well, but exhibits pronounced oscillations in the rapidly evolving parallel flow relaxation. In contrast, the semi-analytical propagator accurately reproduces both the temperature and parallel flow evolution with the same large step. This demonstrates its ability to accurately capture the relaxation dynamics without the stability restriction of explicit methods or the insufficient damping of stiff modes observed in the Crank-Nicolson method. 

\begin{figure}[htbp]
\centering
\begin{subfigure}[b]{0.495\textwidth}
  \includegraphics[width=\textwidth]{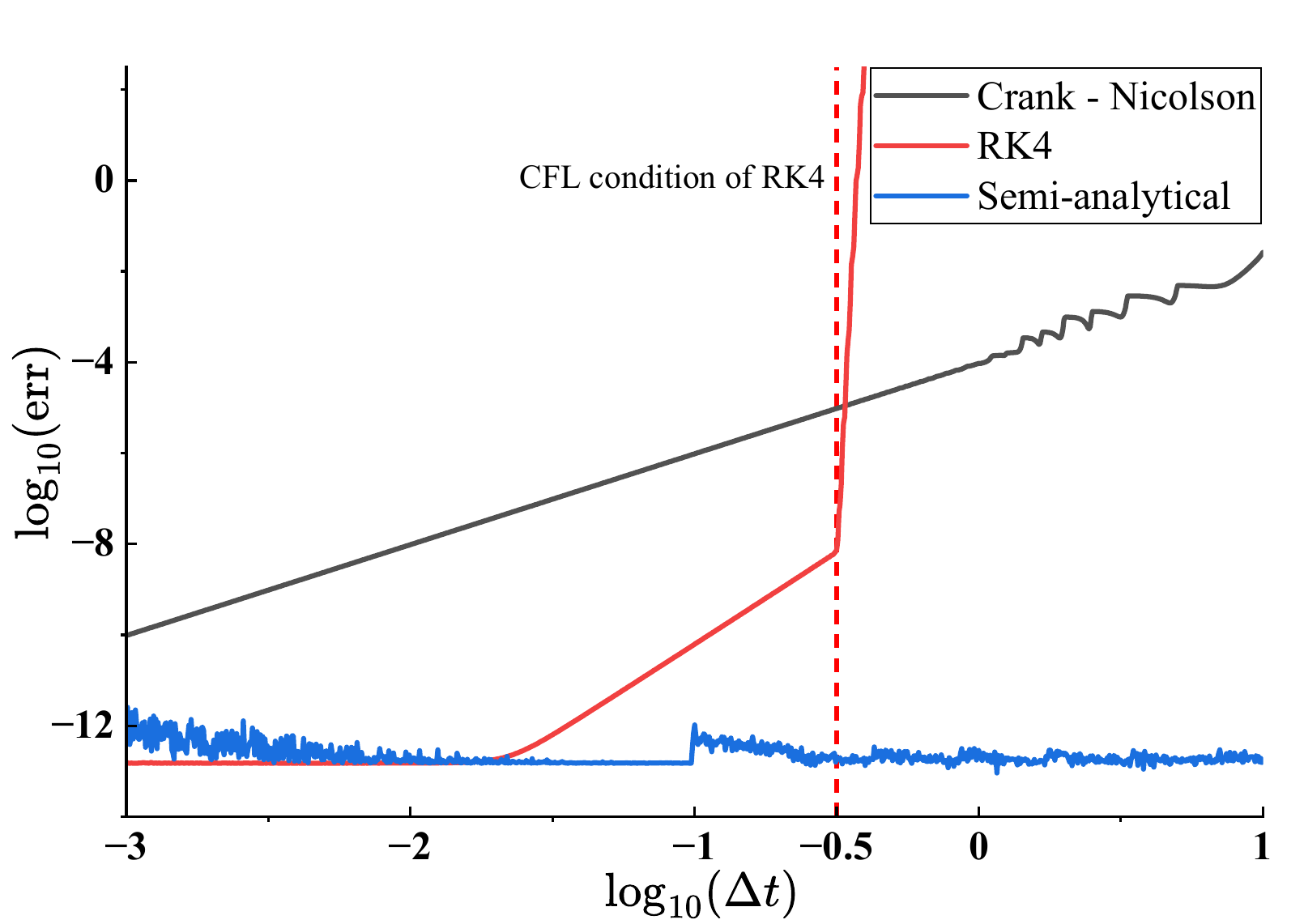}
  \caption{Convergence curves}
  \label{fig:4.1}
\end{subfigure}
\hfill
\begin{subfigure}[b]{0.495\textwidth}
  \includegraphics[width=\textwidth]{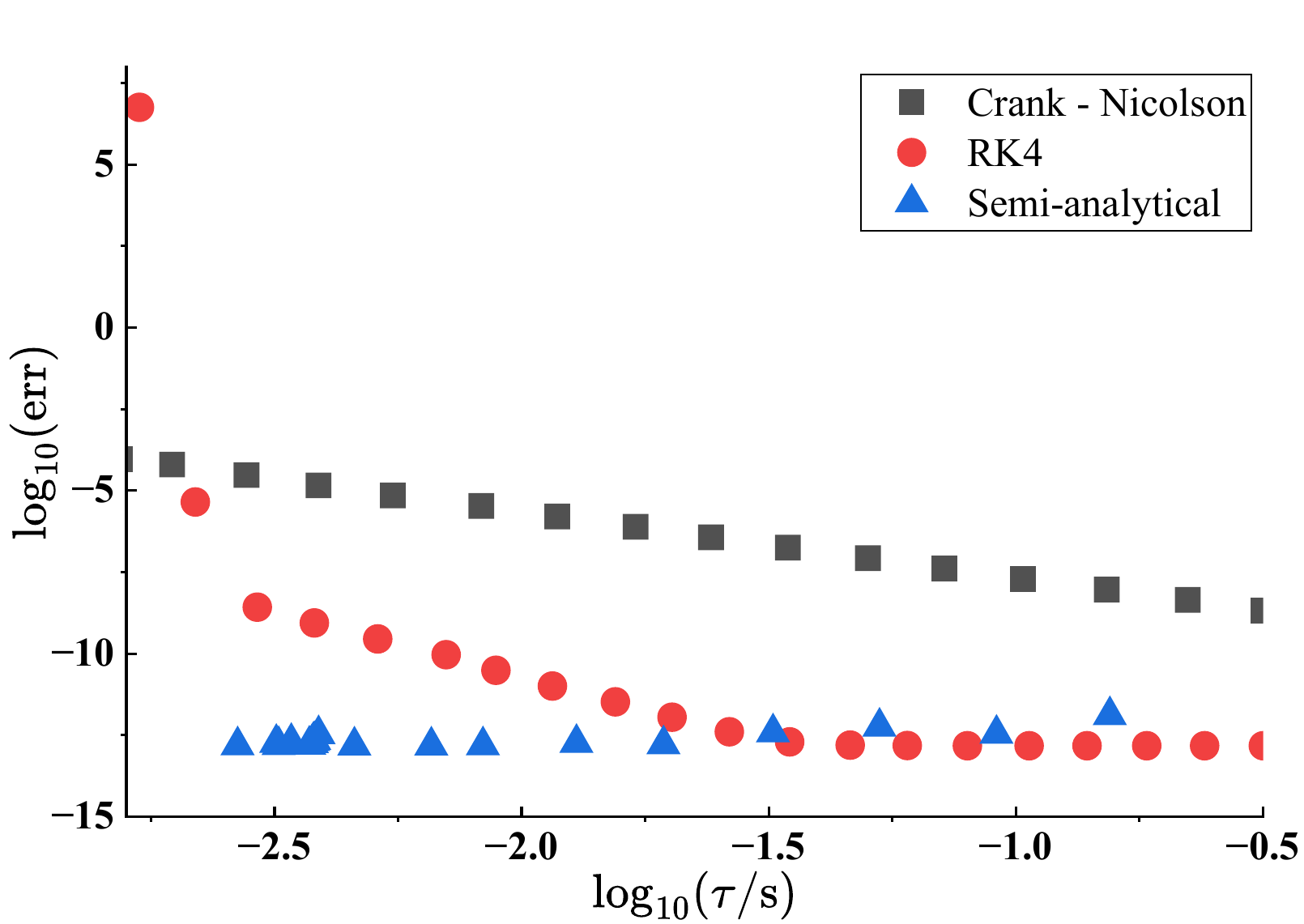}
  \caption{Computational efficiency}
  \label{fig:4.2}
\end{subfigure}
\caption{Convergence and efficiency of RK4, Crank-Nicolson, and semi-analytical propagation for the electron--ion relaxation problem. (a) Relative error at $T_{\mathrm{end}}=10$ as a function of the time step size $\Delta t$. The red dashed line indicates the stability threshold of RK4 at $\log_{10}(\Delta t)\approx-0.5$. (b) Relative error as a function of computational time $\tau$ (in seconds). Points closer to the lower-left corner indicate higher computational efficiency, corresponding to higher accuracy achieved with shorter computational times. The black line and squares, red line and circles, blue line and triangles represent the Crank-Nicolson method, RK4, and the semi-analytical method, respectively.}
\label{fig:4}
\end{figure}

We further quantify the convergence and efficiency of the above three time integration schemes. The spectral coefficients are evolved to a fixed final time $T_{\mathrm{end}}=10$, and numerical error relative to the matrix-exponential reference solution is measured by
\begin{align}
    \text{err} & = \sqrt{\frac{\sum_{s,l,m}|\hat{f}_{s,lm}^{\text{num}}(T_{\text{end}})-\hat{f}_{s,lm}^{\text{exact}}(T_{\text{end}})|^2}{\sum_{s,l,m}|\hat{f}_{s,lm}^{\text{exact}}(T_{\text{end}})|^2}},
    \label{eq:28.1} \\
    s & = \text{i},\text{e}\qquad l = 0,...,N_l, \qquad m = 0,...,N_m. \label{eq:28.2}
\end{align}
For the reduced formulation, the conserved coordinates are reconstructed before evaluating the error. We set $T_{\text{end}}=10$ and consider the time step $\Delta t$ over the interval $[10^{-3},10]$, and the resulting convergence and efficiency comparisons are presented in figure~\ref{fig:4}. RK4 and Crank-Nicolson exhibit the expected fourth- and second-order convergence within their respective accuracy regimes. Beyond the explicit stability threshold of $\log_{10}(\Delta t)\approx-0.5$, the RK4 error increases rapidly. The Crank-Nicolson method remains stable but develops noticeable oscillations at long time steps, which is consistent with its behavior in short-term parallel flow calculation. By comparison, the semi-analytical propagator maintains errors close to the round-off level throughout the investigated range. This behavior can be explained from the semigroup property of the matrix exponential
\begin{equation}
    \exp(\boldsymbol{L}\cdot n\Delta t) = [\exp(\boldsymbol{L}\cdot\Delta t)]^n.
    \label{eq:29}
\end{equation}
Therefore, repeated application of the semi-analytical propagation introduces no discretization error in exact arithmetic. The small errors observed in figure~\ref{fig:4.1} arise primarily from the finite precision of the matrix exponential and the accumulation of round-off errors during successive matrix operations.   

Figure~\ref{fig:4.2} compares the computational efficiency of the three methods. Here, the actual computational time $\tau$ (in seconds) accounts only for the time-integration stage and excludes the one-time cost of precomputing the evolution matrices. As shown in the figure, the semi-analytical method consistently achieves errors close to $10^{-12}\sim10^{-13}$ with relatively short computational times, whereas the Crank-Nicolson method exhibits substantially larger errors over the investigated range. Although RK4 can eventually attain comparable accuracy, it requires considerably more computational time and is additionally subject to the aforementioned stability restriction.

\begin{figure}[htbp]
\centering
\begin{subfigure}[b]{0.495\textwidth}
  \includegraphics[width=\textwidth]{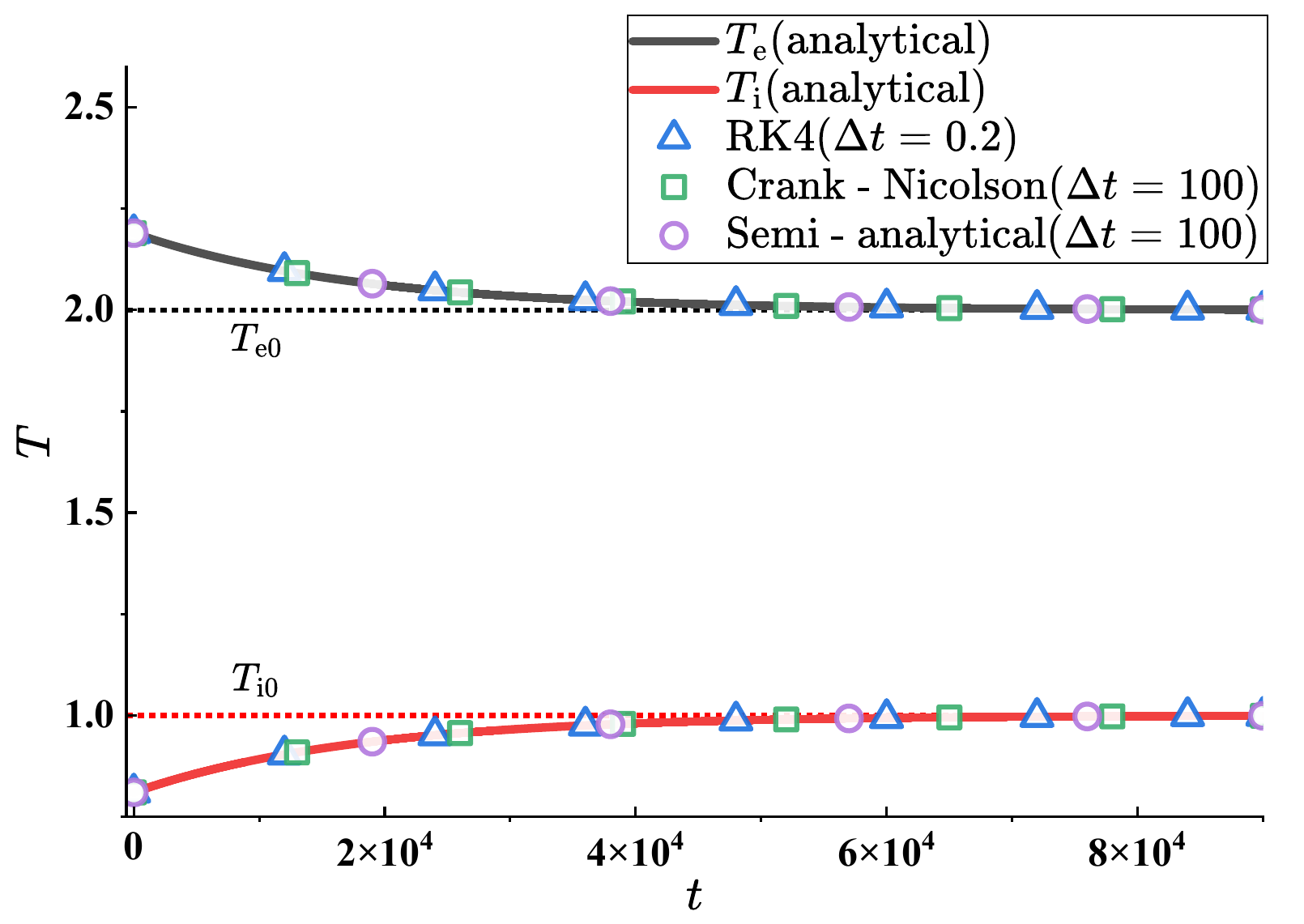}
  \caption{Temperature relaxation}
  \label{fig:5.1}
\end{subfigure}
\hfill
\begin{subfigure}[b]{0.495\textwidth}
  \includegraphics[width=\textwidth]{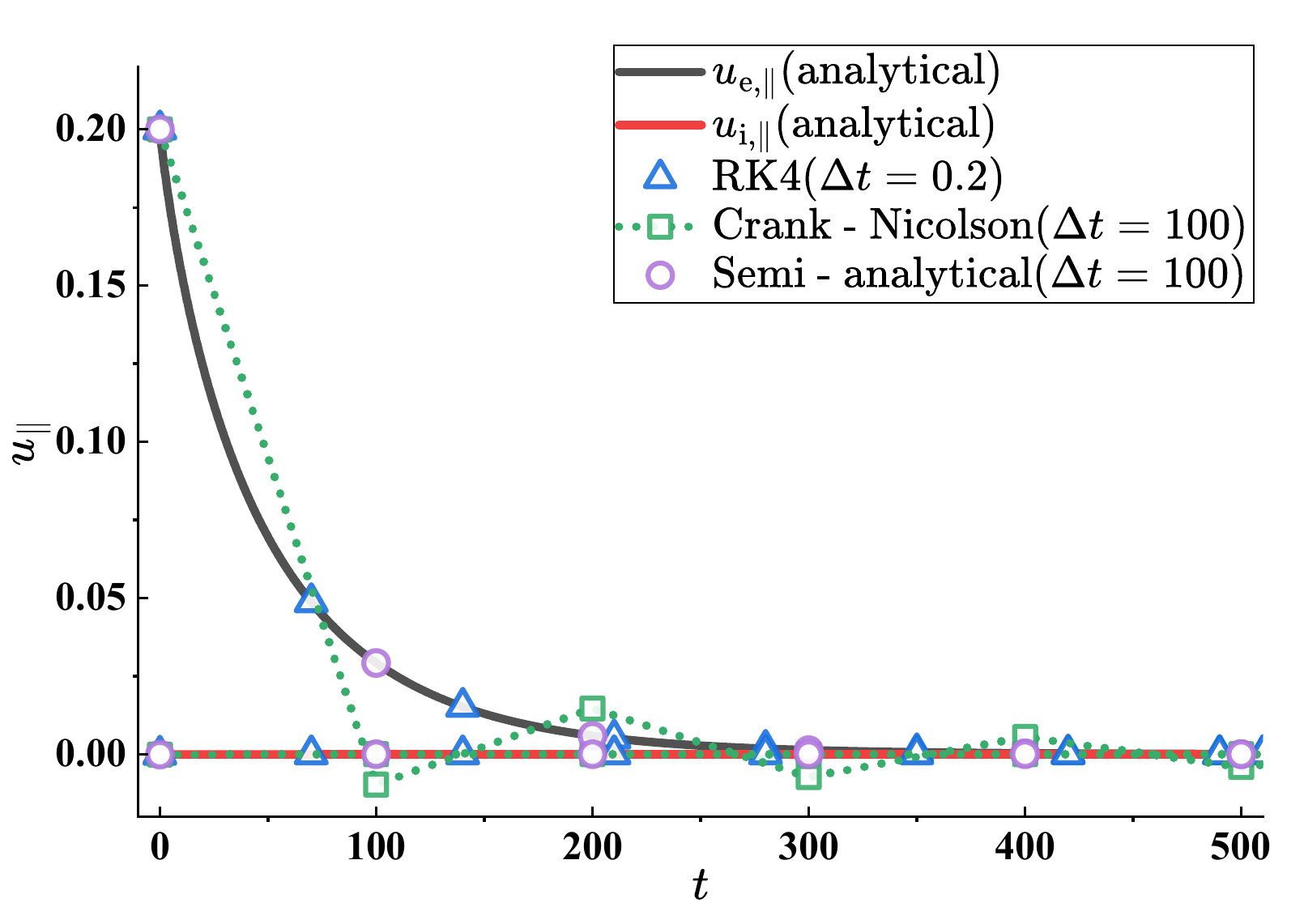}
  \caption{Parallel flow relaxation}
  \label{fig:5.2}
\end{subfigure}
\caption{Collisional relaxation of electron and ion temperatures (a) and parallel flows (b) for unequal-temperature reference Maxwellians with vanishing initial total parallel momentum and energy perturbations. The reference temperatures are $T_{\text{e}0}=2$ and $T_{\text{i}0}=1$. The curves and symbols have the same meanings as in figure~\ref{fig:3}, except that the time step for the Crank-Nicolson and semi-analytical propagation is adjusted to $\Delta t=100$.}
\label{fig:5}
\end{figure}

Similarly, we consider the unequal background temperature case with $T_{\text{e}0}=2.0$ and $T_{\text{i}0}=1.0$. The corresponding background thermal speeds are $v_{\text{e,th}}=2.0$ and $v_{\text{i,th}}\approx 0.033$. The initial distribution functions are again taken to be drifting Maxwellians, with the dimensionless parameters set to $r_{\text{i}} = 0.9$, $r_{\text{e}} \approx 1.043$, $\eta_{\text{i}} \approx - 0.0033$ and $\eta_{\text{e}} =0.1$. Accordingly, the initial temperatures are $T_{\text{i,init}}  = 0.81$ and $T_{\text{e,init}} \approx 2.177$, while the initial parallel drift velocities are $u_{\text{i,init}} \approx -1.089\times 10^{-4}$ and $u_{\text{e,init}} = 0.2$. These initial conditions are chosen such that the initial total parallel momentum and energy perturbations vanish, i.e. $\mathscr{P}_0 = \mathscr{W}_0=0$ and the unequal-temperature affine contributions vanish. Consequently, the expected asymptotic state has both species relaxing to zero parallel flow, while their temperatures return to their respective background values $T_{s0}$. The results obtained by three time integration schemes are presented in fig.~\ref{fig:5}, which are highly consistent with the equal temperature case in fig.~\ref{fig:3}. All three methods reproduce the temperature response, whereas the rapidly relaxing parallel flow component again distinguishes their temporal behavior. At $\Delta t=100$, Crank-Nicolson exhibits pronounced numerical oscillations, while the semi-analytical propagator follows the reference relaxation without loss of accuracy.  

\begin{figure}[htbp]
\centering
\begin{subfigure}[b]{0.495\textwidth}
  \includegraphics[width=\textwidth]{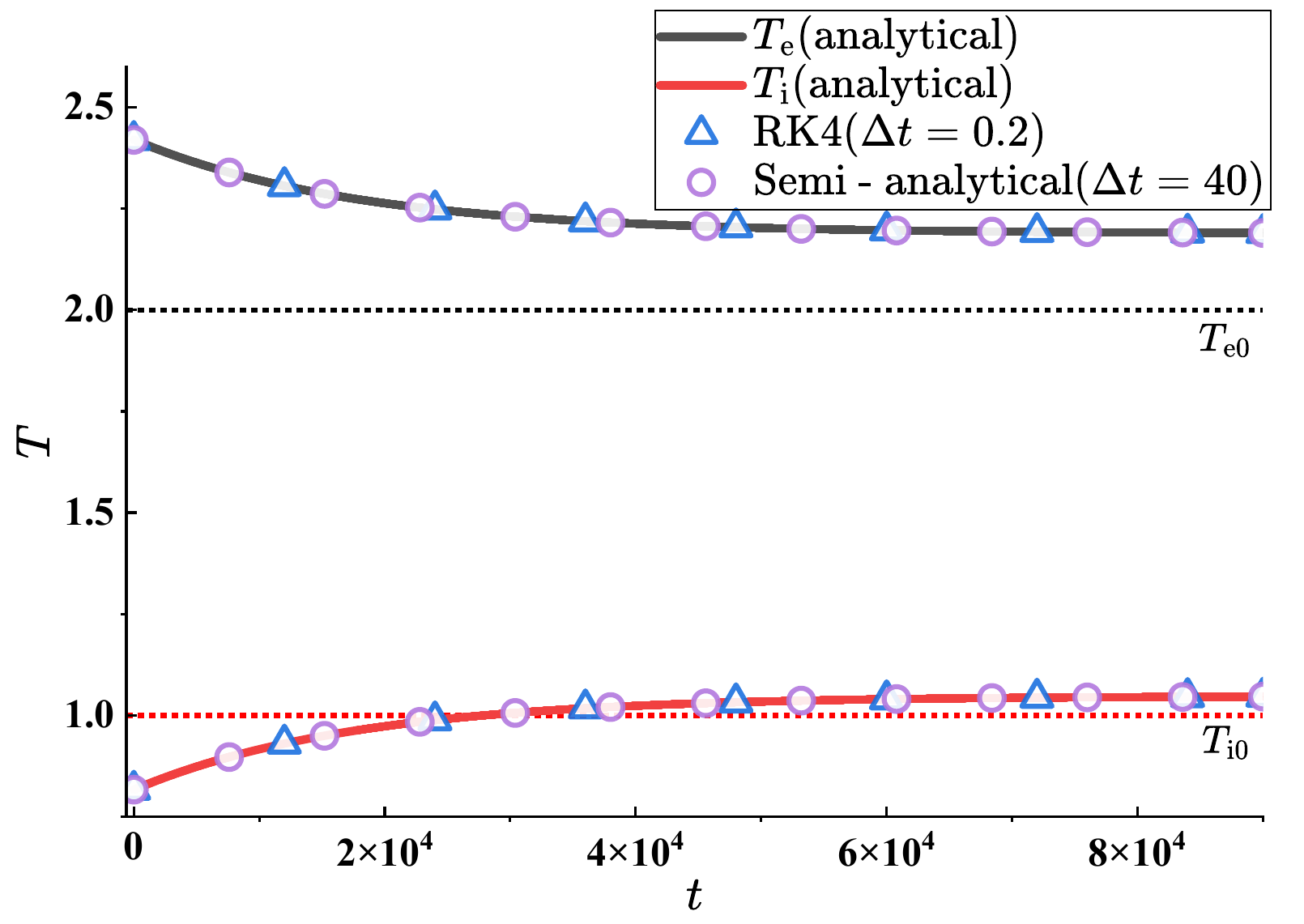}
  \caption{Temperature relaxation}
  \label{fig:7.1}
\end{subfigure}
\hfill
\begin{subfigure}[b]{0.495\textwidth}
  \includegraphics[width=\textwidth]{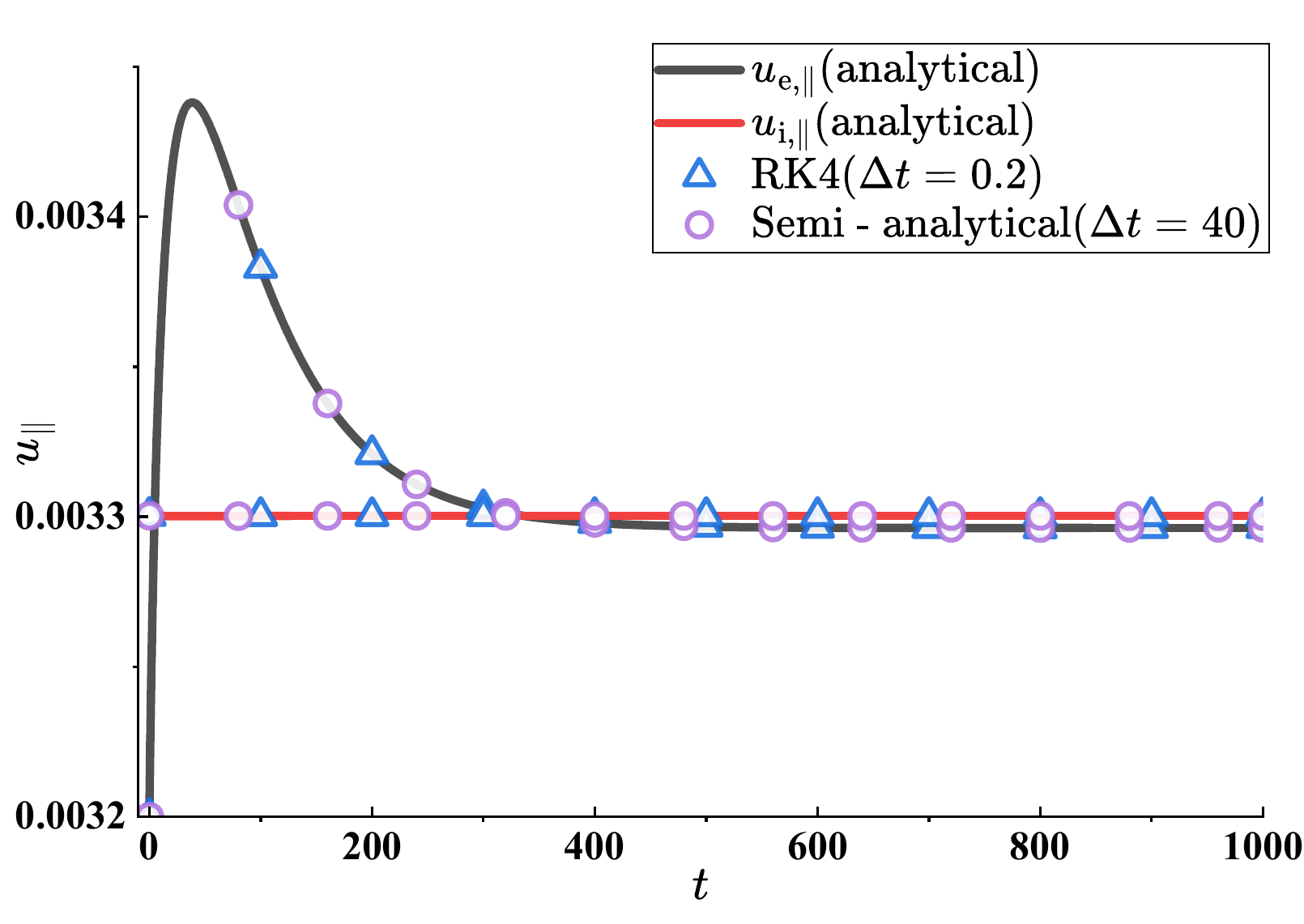}
  \caption{Parallel flow relaxation}
  \label{fig:7.2}
\end{subfigure}
\caption{Collisional relaxation of electron and ion temperatures (a) and parallel flows (b) for unequal-temperature reference Maxwellians with nonzero initial total parallel momentum and energy perturbations. The reference temperatures are $T_{\text{e}0}=2$ and $T_{\text{i}0}=1$. The collision steps for RK4 and semi-analytical propagation are $\Delta t=0.2$ and $\Delta t=40$, respectively.}
\label{fig:7}
\end{figure}

Finally, to examine the role of the unequal-temperature affine contributions, we modify the initial conditions of the preceding unequal-temperature case by setting $r_{\text{e}} =1.1$, $\eta_{\mathrm{i}}=0.1$ and $\eta_{\mathrm{e}}=0.0016$, while keeping all other parameters unchanged. Unlike the previous case with vanishing initial invariants, the nonzero total parallel momentum and energy perturbations introduce finite affine contributions into the reduced collision equations. Consequently, the reduced variables relax toward a shifted stationary state rather than zero, as described by Eq.~\eqref{eq:22.2}.
The corresponding results are presented in figure~\ref{fig:7}. The semi-analytical propagator with $\Delta t=40$ accurately reproduces the temperature and parallel-flow evolution obtained using RK4 with $\Delta t=0.2$, in agreement with the reference solution. This agreement demonstrates that the invariant reduction correctly retains the influence of the conserved coordinates on collisional relaxation for unequal reference temperatures.

Overall, the reduced semi-analytical method exhibits clear advantages over the representative explicit (RK4) and implicit (Crank-Nicolson) schemes considered in this subsection. RK4 provides high accuracy at small time steps but is severely constrained by the stability condition. Although the Crank-Nicolson method is unconditionally stable, its lack of L-stability leads to insufficient damping of stiff modes and deteriorating accuracy at large time steps. The semi-analytical method avoids both limitations: it introduces no time-step restriction associated with the stability or temporal discretization of the full linear collision evolution, and maintains round-off accuracy over the entire range of time steps examined. Since the time variable in the collision evolution problem is normalized by the collision frequency, this property effectively removes the collision-frequency-based stability restriction on the time step $\Delta t$, in agreement with the theoretical analysis presented in section 3.

\subsection{Spitzer--H\"arm parallel transport and Onsager symmetry }

~~~~To further assess the accuracy of the spectral formulation of the fully linearized collision operator, we consider the steady-state parallel Spitzer-Härm problem \cite{Spitzer_Harm_1953}, which describes the electron response to an applied parallel electric field and prescribed parallel gradients of electron pressure and temperature. The resulting departure of the electron distribution from its equilibrium state is determined by the balance between these driving forces and electron-electron and electron-ion collisions. The electron and ion reference Maxwellians have the same background temperature in this problem, namely $T_{\text{e}0}=T_{\text{i}0}$, while the ions are maintained in an unperturbed Maxwellian background. The linearized steady-state kinetic equation is therefore given by
\begin{equation}
    C(f_\text{e},F_{\text{e}0})+C(F_{\text{e}0},f_\text{e})+C(f_\text{e},F_{\text{i}0})
    =-v_\parallel\left[I_1+\left(x_\text{e}^2-\frac{5}{2}\right)I_2\right]F_{\text{e}0},
    \label{eq:30.1}
\end{equation}
where
\begin{equation}
    x_\text{e}=\frac{v}{v_{\text{e},\mathrm{th}}}, \qquad
    I_1=-\frac{eE_\parallel}{T_{\text{e}0}}-\nabla_\parallel\ln p_{\text{e}0}, \qquad
    I_2=-\nabla_\parallel\ln T_{\text{e}0}.
    \label{eq:30.2}
\end{equation}
The two thermodynamic forces, $I_1$ and $I_2$, represent the combined effects of the parallel electric field and electron pressure gradient, and the parallel electron temperature gradient, respectively. The parallel flow and heat flux responses are characterized by four normalized transport coefficients, namely
\begin{align}
    & \frac{4m_\text{e} \tau_{\text{e}\text{i}}^{-1}}{3\sqrt{\pi}n_{\text{e}0}T_{\text{e}0}}\int v_{\parallel} f_{\text{e}} \text{d}^3v  = L_{11} I_1 + L_{12} I_2, \label{eq:31.1} \\
    & \frac{4m_\text{e} \tau_{\text{e}\text{i}}^{-1}}{3\sqrt{\pi}n_{\text{e}0}T_{\text{e}0}}\int v_{\parallel}(x_\text{e}^2 - \frac{5}{2})f_{\text{e}}\text{d}^3 v = L_{21}I_1 + L_{22} I_2, \label{eq:31.2}
\end{align}
Here, $\tau_{\text{ei}}= \frac{4\pi \epsilon_0^2 m_\text{e}^2 v_{\text{e},\text{th}}^3}{e^4 n_{\text{i}0} \ln\Lambda}$ is the electron-ion collision time. The Onsager symmetry requires the two cross-coupling coefficients to satisfy $L_{12} = L_{21}$, which follows from the self-adjointness of the collision operator. 

\begin{table}[htbp]
    \centering
    \begin{tabular}{cccc}
        \toprule
        Spitzer coefficient &  Numerical solutions  &  Reference solutions & Relative error \\
        \midrule
        $L_{11}$    & $1.974445239198215$   &  $1.9757$   & $0.064\%$ \\
        $L_{12}$    & $1.388073911247173$   & $1.3889$  & $0.059\%$   \\
        $L_{21}$    & $1.388073911247173$   & $1.3889$  & $0.059\%$  \\
        $L_{22}$    & $4.177201817776760$   & $4.1789$ & $0.041\%$   \\
        \bottomrule
    \end{tabular}
    \caption{Spitzer-Härm transport coefficients obtained with $N_m = 20$, compared with the reference values reported by Belli and Candy~\cite{Belli_2012}.}
    \label{tab:2}
\end{table}

An important feature of this problem is that the driving term on the right-hand side of eq.\eqref{eq:30.1} contains only the first-order Legendre polynomial term, since its angular dependence is proportional to $v_{\parallel}=v\lambda$. The transport coefficients can therefore be obtained from the $l=1$ sector alone, with their convergence determined solely by the Laguerre truncation order $N_m$. With $N_m=20$, the corresponding transport coefficients are listed in table~\ref{tab:2}, together with the reference solutions calculated by Belli and Candy~\cite{Belli_2012}. All four coefficients agree with the reference results to within $10^{-3}$. In particular, $L_{12}$ and $L_{21}$ agree to all the digits reported in the table, providing an initial verification of the Onsager symmetry.   

\begin{figure}[htbp]
\centering
\begin{subfigure}[b]{0.495\textwidth}
\includegraphics[width=\textwidth]{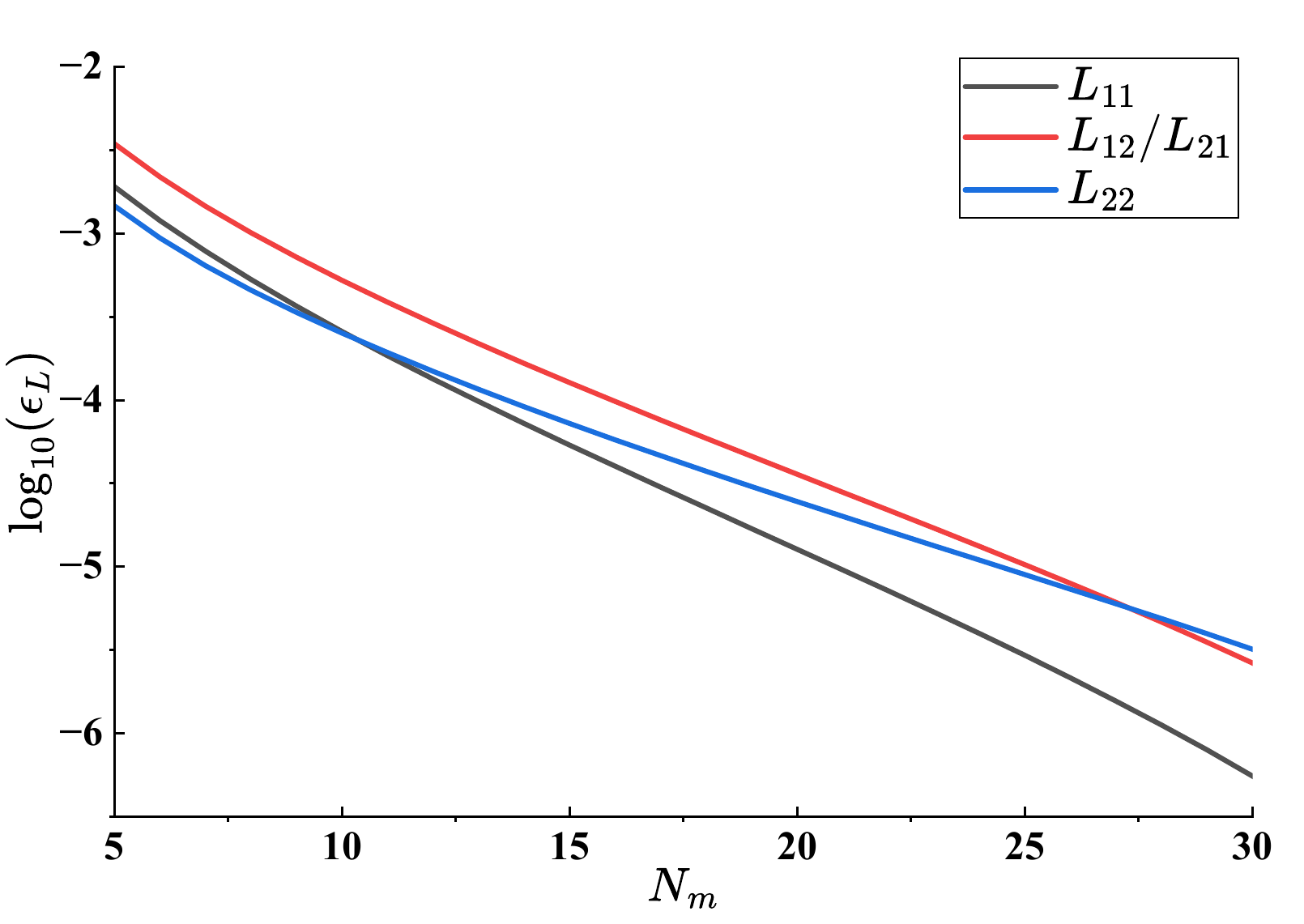}
\caption{Spectral convergence}
\label{fig:6.1}
\end{subfigure}
\hfill
\begin{subfigure}[b]{0.495\textwidth}
\includegraphics[width=\textwidth]{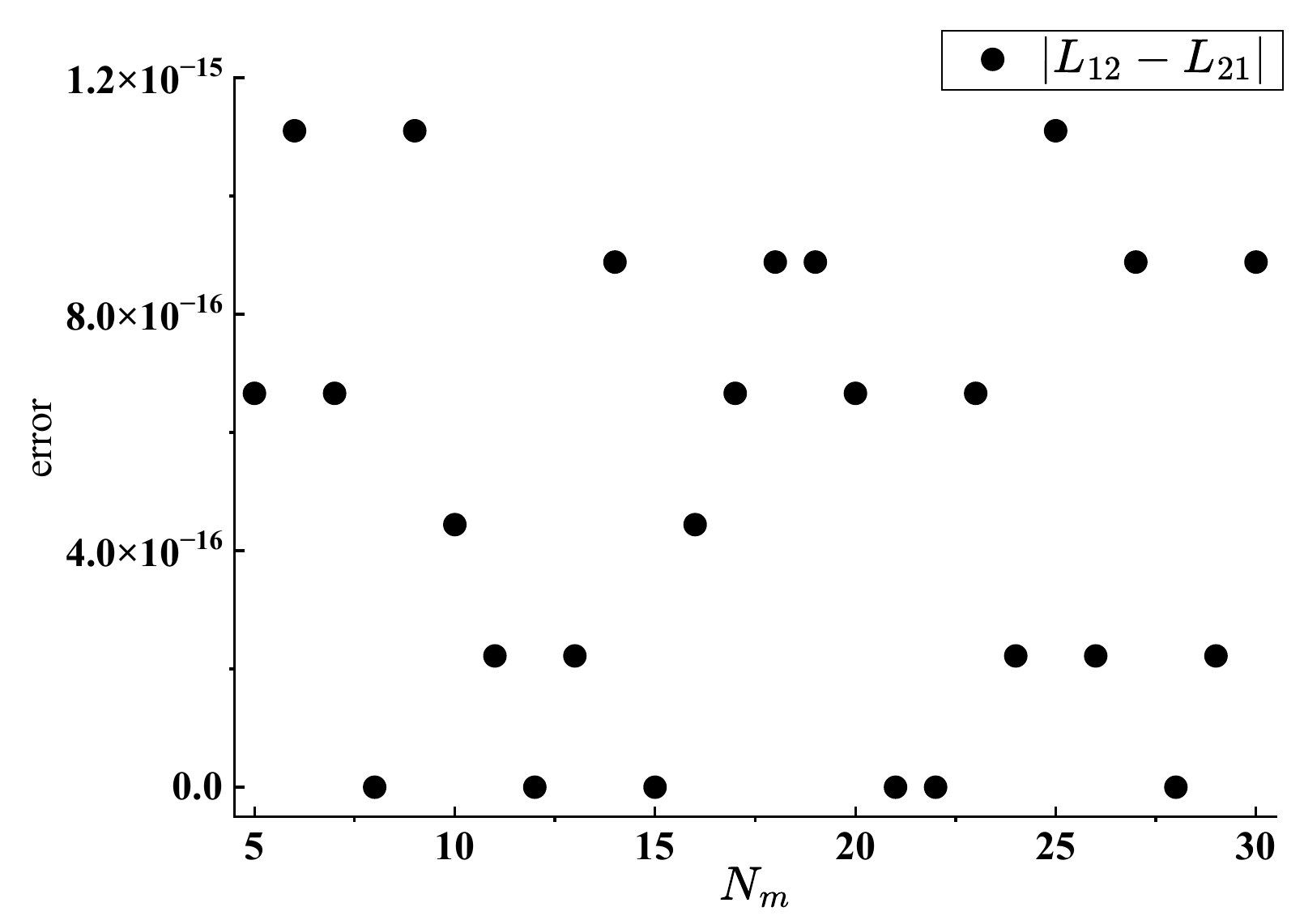}
\caption{Onsager symmetry}
\label{fig:6.2}
\end{subfigure}
\caption{Spectral convergence and Onsager symmetry of the Spitzer--H\"arm transport coefficients. (a) Relative errors of $L_{11}$, $L_{12}/L_{21}$, and $L_{22}$ as functions of $N_m$, using the $N_m=40$ results as numerical references. (b) Absolute difference $|L_{12}-L_{21}|$ as a function of $N_m$, illustrating the preservation of Onsager symmetry to machine precision.}
\label{fig:6}
\end{figure}

We further investigate the spectral convergence of the transport coefficients and the preservation of Onsager symmetry for different values of $N_m$. Figure~\ref{fig:6.1} shows the relative errors $\epsilon_{L}$ defined by
\begin{equation}
    \epsilon_{L} = \frac{|L(N_m)-L(40)|}{|L(40)|}, \label{eq:32}
\end{equation}
where $L(40)$ is treated as a high-resolution reference value for each transport coefficient. As shown in the figure, the errors of all four coefficients decrease systematically with increasing $N_m$, exhibiting clear spectral convergence. Figure~\ref{fig:6.2} presents the absolute difference $|L_{12}-L_{21}|$ as a function of $N_m$. Throughout the investigated range, this difference remains at round-off level without exhibiting any dependence on the Laguerre truncation order $N_m$. This demonstrates that the Onsager symmetry is preserved to machine precision over the entire range of spectral resolutions considered. The above results provide an independent verification of the accuracy and physical consistency of the spectral representation of the fully linearized collision operator model established in this work.

\section{Conclusions}

~~~~An exact collision-invariant reduction of the full linearized Fokker--Planck operator has been developed for collisional dynamics in magnetically confined plasmas. In the Legendre--Laguerre spectral representation, the independently conserved particle numbers, total parallel momentum, and total energy are separated analytically from the relative flows, relative temperature perturbations, and higher-order velocity-space structures. Their initial values therefore enter the remaining evolution only through time-independent unequal-temperature source terms, which enforces the conservation laws due to the reduced structure.

For fixed reference Maxwellians, the reduced collision dynamics is propagated semi-analytically through a matrix exponential without temporal truncation error or collision-frequency-based stability restriction on the time step size. The reduced collision matrices possess strictly negative real eigenvalues for equal reference temperatures, while numerical calculations confirm the stability over a wide range of typical physical parameters. In the electron-ion relaxation tests, the semi-analytical scheme accurately reproduced both temperature and parallel flow relaxation at time steps for which the explicit RK4 scheme became unstable or the implicit Crank-Nicolson scheme produced oscillations in the rapidly relaxing flow, with the relative error constrained at round-off level. The unequal-temperature tests with nonzero conserved perturbations further demonstrate the role of the affine contributions in determining the steady state. The Spitzer--H\"arm benchmark confirms the accuracy of the spectral collision representation, with all four parallel transport coefficients agreeing with reference results to within $10^{-3}$ and Onsager symmetry preserved to machine precision.

The present formulation provides a basis for conservative collision updates in kinetic simulations of fusion plasmas. Its ability to separate collision invariants from the relaxing velocity-space structures and accurately propagate the remaining dynamics is particularly relevant to neoclassical and gyrokinetic calculations involving widely separated collision time scales. Future work will address the extension to multiple interacting species and the implementation of the semi-analytical collision update in a complete gyrokinetic solver.

\section*{Acknowledgment}

~~~~This work was supported by the Strategic Priority Research Program of the Chinese Academy of Sciences under Grant No. XDB0790201, the National Natural Science Foundation of China (Nos. 12675293 and 12405275) and the International Partnership Program of Chinese Academy of Sciences (No. 145GJHZ2025017BS). Part of the numerical calculations in this work were performed on ShenMa High Performance Computing Cluster in Institute of Plasma Physics, Chinese Academy of Sciences and Hefei advanced computing center.

\section*{Appendix A. Explicit expressions for the projected field particle and test particle matrices}

\renewcommand{\theHequation}{\theequation}
\setcounter{equation}{0}
\renewcommand{\theequation}{A\arabic{equation}}

~~~~In this appendix, we provide the explicit matrix elements of the two $(N_m+1)\times(N_m+1)$ matrices appearing in the $l$th order spectral evolution equation eq.\eqref{eq:8.1}. The matrix $\widetilde{\boldsymbol{C}}_{\text{T}}^l(c_{ab},\mu_{ab})$ corresponds to the projection of the test particle contribution $C(f_a,F_{b0})$, whereas $\widetilde{\boldsymbol{C}}_{\text{F}}^l(c_{ab},\mu_{ab})$ corresponds to that of the field particle contribution $C(F_{a0},f_b)$. For simplicity, we omit the species subscripts and write $c=c_{ab}$ and $\mu=\mu_{ab}$. Similar expressions for the projected test and field particle contributions have been presented in~\cite{Belli_2012}.

For the projected field particle matrix $\widetilde{\boldsymbol{C}}_{\text{F}}^l(c,\mu)$, its $(m,m_0)$ matrix element is given by
\begin{align}
    & \left[\widetilde{\boldsymbol{C}}^l_{\text{F}}(c,\mu)\right]_{m,m_0} = \frac{2m!}{\Gamma(m+k+\frac{3}{2})}\sum_{i=0}^m \sum_{j=0}^{m_0} \Lambda_{mi}^l \Lambda_{m_0 j}^l \cdot D_{ij}^l(c,\mu),
    \label{eq:A-1}\\
    & \Lambda_{mi}^l = (-1)^i\frac{\Gamma(m+k+\frac{3}{2})}{i!(m-i)!\Gamma(i+k+\frac{3}{2})},\qquad m,m_0 = 0,...,N_m, \label{eq:A-2}
\end{align}
where $k=k(l)$ is the $l$-dependent Laguerre basis index defined in section 2. The summation kernel $D_{ij}^l(c,\mu)$ is defined as
\begin{align}
    & D_{ij}^l(c,\mu) =
    \frac{\mu c^{2j+k}}{2(1+c^2)^{i+j+k+\frac{3}{2}}}
    \Gamma(i+j+k+\frac{3}{2}) \nonumber \\
    & -\frac{2}{2l+1}
    \left[
    \frac{1}{c^{l+3}}\mathcal{F}(c,2i+k-l+1,2j+k+l+2)
    +c^{l-2}\mathcal{G}(c,2i+k+l+2,2j+k-l+1)
    \right] \nonumber \\
    &+\frac{2(1-\mu)}{2l+1}
    \left[
    \frac{l+1}{c^{l+3}}\mathcal{F}(c,2i+k-l+1,2j+k+l+2)
    -lc^{l-2}\mathcal{G}(c,2i+k+l+2,2j+k-l+1)
    \right] \nonumber \\
    &+\frac{2(l+1)(l+2)}{(2l+1)(2l+3)}
    \left[
    \frac{1}{c^{l+5}}\mathcal{F}(c,2i+k-l+1,2j+k+l+4)
    +c^{l-2}\mathcal{G}(c,2i+k+l+4,2j+k-l+1)
    \right] \nonumber \\
    &-\frac{2l(l-1)}{(2l-1)(2l+1)}
    \left[
    \frac{1}{c^{l+3}}\mathcal{F}(c,2i+k-l+3,2j+k+l+2)
    +c^{l-4}\mathcal{G}(c,2i+k+l+2,2j+k-l+3)
    \right].
    \label{eq:A-3}
\end{align}
Here, two parameter-dependent integrals $\mathcal{F}(c,A,B)$ and $\mathcal{G}(c,A,B)$ are given by
\begin{align}
    \mathcal{F}(c,A,B)&=\int_{0}^{\infty}\exp(-x^2)x^A\int_0^{cx}\exp(-y^2)y^B\text{d}y\text{d}x, \label{eq:A-4} \\
    \mathcal{G}(c,A,B)&=\int_{0}^{\infty}\exp(-x^2)x^A\int_{cx}^{\infty}\exp(-y^2)y^B\text{d}y\text{d}x. \label{eq:A-5}
\end{align}

For the projected test particle matrix $\widetilde{\boldsymbol{C}}_{\text{T}}^l(c,\mu)$, its $(m,m_0)$ matrix element takes the similar form 
\begin{align}
    & \left[\widetilde{\boldsymbol{C}}^l_{\text{T}}(c,\mu)\right]_{m,m_0} = \frac{2m!}{\Gamma(m+k+\frac{3}{2})}\sum_{i=0}^m \sum_{j=0}^{m_0} \Lambda_{mi}^l \Lambda_{m_0 j}^l \cdot E_{ij}^l(c,\mu), \nonumber \\
    & m,m_0 = 0,...,N_m,
    \label{eq:A-6}
\end{align}
where the corresponding summation kernel $E_{ij}^l(c,\mu)$ is given by
\begin{align}
    & E_{ij}^l(c,\mu) = \frac{l(l+1)}{4c^5}\mathcal{F}(c,2i+2j+2k-3,2)-\frac{l(l+1)}{4c^3}\mathcal{F}(c,2i+2j+2k-1,0) \nonumber \\
    & -\frac{2}{c^3}\left(\mu -\frac{1}{c^2}\right)\mathcal{F}(c,2i+2j+2k+1,2)+\frac{1}{c^3}\left(\mu -\frac{2}{c^2}\right)(2j+k)\mathcal{F}(c,2i+2j+2k-1,2) \nonumber \\
    & + \left(\mu -\frac{1}{c^2}\right)\frac{\Gamma(i+j+k+\frac{3}{2})}{2(1+c^2)^{i+j+k+\frac{3}{2}}} +\frac{1}{2c^5}(2j+k)(2j+k-2)\mathcal{F}(c,2i+2j+2k-3,2) \nonumber \\
    & +\frac{(2j+k)\Gamma(i+j+k+\frac{1}{2})}{4c^2(1+c^2)^{i+j+k+\frac{1}{2}}}. \label{eq:A-7}
\end{align}

\section*{Appendix B. Specific derivations and expressions of the invariant-reduced evolution systems}

\renewcommand{\theHequation}{\theequation}
\setcounter{equation}{0}
\renewcommand{\theequation}{B\arabic{equation}}

~~~~In this appendix, we present the detailed derivation of the invariant-reduced evolution systems in Section 3.1. The explicit expressions for the corresponding reduced evolution matrices and unequal-temperature residuals are also provided.

\subsection*{B.1. Low-order row and column relations of the projected collision matrices}

~~~~We first present the low-order row and column relations of the projected collision matrices ($\widetilde{\boldsymbol{C}}_{\mathrm T}^l$ and $\widetilde{\boldsymbol{C}}_{\mathrm F}^l$)  required for the reduction. 

For the $l=0$ projected collision matrices associated with the particle number coefficient, their 0th rows vanish,
\begin{equation}
    \left[\widetilde{\boldsymbol{C}}^0_{\text{T}}(c,\mu)\right]_{0,m_0} = \left[\widetilde{\boldsymbol{C}}^0_{\text{F}}(c,\mu)\right]_{0,m_0}=0,\qquad m_0 = 0,...,N_m. 
    \label{eq:B-1}
\end{equation}
As discussed in~\cite{Yamagishi_2022}, eq.\eqref{eq:B-1} is in fact the matrix form of the particle number conservation. Their 0th columns are identical and proportional to the unequal-temperature coefficient $(\mu-c^{-2})$, namely
\begin{equation}
    \left[\widetilde{\boldsymbol{C}}^0_{\text{T}}(c,\mu)\right]_{m,0} = \left[\widetilde{\boldsymbol{C}}^0_{\text{F}}(c,\mu)\right]_{m,0} \triangleq R^0_m(c,\mu)\propto(\mu-c^{-2}),\qquad m = 0,...,N_m.
    \label{eq:B-2}
\end{equation}

For the $l=1$ matrices related to parallel momentum, their 0th rows satisfy
\begin{align}
    & \left[\widetilde{\boldsymbol{C}}_{\text{T}}^1\left(\frac{1}{c},\frac{1}{\mu}\right)\right]_{0,m_0} = -\frac{c^4}{\mu}\left[\widetilde{\boldsymbol{C}}_{\text{F}}^1(c,\mu)\right]_{0,m_0} \label{eq:B-2.1} \\
    &  \left[\widetilde{\boldsymbol{C}}_{\text{F}}^1\left(\frac{1}{c},\frac{1}{\mu}\right)\right]_{0,m_0} = -\frac{c^4}{\mu}\left[\widetilde{\boldsymbol{C}}_{\text{T}}^1(c,\mu)\right]_{0,m_0},\qquad m_0 = 0,...,N_m, \label{eq:B-2.2}
\end{align}
which are equivalent to parallel momentum conservation according to~\cite{Yamagishi_2022}. And their 0th columns satisfy
\begin{align}
    & \left[\widetilde{\boldsymbol{C}}_\text{T}^1(c,\mu)\right]_{m,0}+c\left[\widetilde{\boldsymbol{C}}_\text{F}^1(c,\mu)\right]_{m,0}  \triangleq R_m^1(c,\mu)\propto(\mu-c^{-2}), \label{eq:B-3.1} \\
    & c\left[\widetilde{\boldsymbol{C}}_\text{T}^1\left(\frac{1}{c},\frac{1}{\mu}\right)\right]_{m,0}+\left[\widetilde{\boldsymbol{C}}_\text{F}^1\left(\frac{1}{c},\frac{1}{\mu}\right)\right]_{m,0} =  cR_m^1\left(\frac{1}{c},\frac{1}{\mu}\right),\qquad m = 0,...,N_m.\label{eq:B-3.2}
\end{align} 

For the $l=0$ energy moments, their 1st rows satisfy
\begin{align}
    \left[\widetilde{\boldsymbol{C}}_\text{T}^0\left(\frac{1}{c},\frac{1}{\mu}\right)\right]_{1,m_0} & = -\frac{c^5}{\mu} \left[\widetilde{\boldsymbol{C}}_\text{F}^0(c,\mu)\right]_{1,m_0}, \label{eq:B-4.1} \\
    \left[\widetilde{\boldsymbol{C}}_\text{F}^0\left(\frac{1}{c},\frac{1}{\mu}\right)\right]_{1,m_0} & = -\frac{c^5}{\mu} \left[\widetilde{\boldsymbol{C}}_\text{T}^0(c,\mu)\right]_{1,m_0},\qquad m_0 = 1,...,N_m. \label{eq:B-4.2}
\end{align}
And their 1st columns satisfy
\begin{align}
    & \left[\widetilde{\boldsymbol{C}}_\text{T}^0(c,\mu)\right]_{m,1}+\left[\widetilde{\boldsymbol{C}}_\text{F}^0(c,\mu)\right]_{m,1}  \triangleq R_m^2(c,\mu) \propto(\mu - c^{-2}),
    \label{eq:B-5.1} \\
    & \left[\widetilde{\boldsymbol{C}}_\text{T}^0\left(\frac{1}{c},\frac{1}{\mu}\right)\right]_{m,1}+\left[\widetilde{\boldsymbol{C}}_\text{F}^0\left(\frac{1}{c},\frac{1}{\mu}\right)\right]_{m,1} = R_m^2\left(\frac{1}{c},\frac{1}{\mu}\right), \qquad m = 1,...,N_m. \label{eq:B-5.2}
\end{align}
An additional identity ensures that the particle number contribution does not alter the conserved total energy coordinate
\begin{equation}
    c^2\mu n_{a0}\alpha_{ab}R_1^0(c,\mu) + n_{b0}\alpha_{ba}R_1^0\left(\frac1c,\frac1\mu\right) = 0.
    \label{eq:B-6}
\end{equation}
Eq.\eqref{eq:B-4.1} and eq.\eqref{eq:B-6} together ensure the conservation of total energy. 

These row relations express the conservation laws of the full linearized collision operator, whereas the column relations determine the coupling between the conserved coordinates and the remaining spectral coefficients. The detailed proofs of the row relations and the explicit expressions for the unequal-temperature residuals associated with the column relations are provided in B.2. And the specific invariant reduction by block decomposition and linear transformations using these relations is presented in B.3.  

\subsection*{B.2. Proofs of the low-order row relations and explicit expressions for the unequal-temperature residuals}

~~~~We now establish the low-order row relations using the explicit projected collision matrices derived in Appendix A. The proofs of the column relations follow analogous procedures and are omitted for brevity. We also present the explicit expressions for the three unequal-temperature residuals arising in these column relations.

Define
\begin{equation}
    J_n(c) = \int_{0}^{\infty} \exp[-(1+c^2)x^2]x^n \text{d}x = \frac{\Gamma \left(\frac{n+1}{2}\right)}{2(1+c^2)^{\frac{n+1}{2}}}.
    \label{eq:B-7}
\end{equation}
The parameter-dependent integrals $\mathcal F(c,A,B)$ and $\mathcal G(c,A,B)$ are defined in eq.\eqref{eq:A-4} and eq.\eqref{eq:A-5}. Interchanging the order of integration gives
\begin{equation}
    \mathcal F(c^{-1},A,B)=\mathcal G(c,B,A), \qquad
    \mathcal G(c^{-1},A,B)=\mathcal F(c,B,A).
    \label{eq:B-8}
\end{equation}
Integration by parts yields
\begin{align}
    2\mathcal F(c,A+2,B)
    &=(A+1)\mathcal F(c,A,B)+c^{B+1}J_{A+B+1}(c),
    \label{eq:B-9.1}\\
    2\mathcal G(c,A+2,B)
    &=(A+1)\mathcal G(c,A,B)-c^{B+1}J_{A+B+1}(c).
    \label{eq:B-9.2}
\end{align}
A useful special case of eq.\eqref{eq:B-9.1} with $A=-1$ is
\begin{equation}
    \mathcal F(c,1,B)=\frac{1}{2}c^{B+1}J_B(c).
    \label{eq:B-10}
\end{equation}
The definition of $J_n(c)$ also gives
\begin{equation}
    J_n(c^{-1})=c^{n+1}J_n(c).
    \label{eq:B-11}
\end{equation}
Both Laguerre bases considered in Section 2 satisfy $k(0)=0$ and $k(1)=1$. We now use these properties to prove the low-order row relations. 

We first consider eq.\eqref{eq:B-1}, which demonstrates that the zeroth rows of the two $l=0$ projected matrices vanish. And we have $i=m=l=k(l)=0$ in this case. According to the definitions of the projected matrices in eq.\eqref{eq:A-1} and eq.\eqref{eq:A-6}, it is sufficient to show that the summation kernels $D_{0j}^0(c,\mu)$ and $E_{0j}^0(c,\mu)$ vanish for arbitrary $j$. For $D_{0j}^0(c,\mu)$, applying the recurrence relations in eq.\eqref{eq:B-9.1}$\sim$eq.\eqref{eq:B-10} yields
\begin{align}
    & D_{0j}^0(c,\mu) = \mu c^{2j}J_{2j+2}(c)-2c^{-3}\mathcal{F}(c,1,2j+2)-2c^{-2}\mathcal{G}(c,2,2j+1)\nonumber \\ 
    & +2(1-\mu)c^{-3}\mathcal{F}(c,1,2j+2) + \frac{4}{3}c^{-5}\mathcal{F}(c,1,2j+4)+\frac{4}{3}c^{-2}\mathcal{G}(c,4,2j+1) \nonumber \\
    & = \mu\left[c^{2j}J_{2j+2}(c)-2c^{-3}\mathcal{F}(c,1,2j+2)\right] \nonumber \\
    & + c^{-2}\left[-2\mathcal{G}(c,2,2j+1)+\frac{4}{3}\mathcal{G}(c,4,2j+1)+\frac{4}{3}c^{-3}\mathcal{F}(c,1,2j+4)\right] \nonumber \\
    & = c^{-2}\left[-\frac{2}{3}c^{2j+2}J_{2j+4}(c)+\frac{4}{3}c^{-3}\mathcal{F}(c,1,2j+4)\right]=0. \label{eq:B-12}
\end{align}
Similarly, for $E_{0j}^0(c,\mu)$, we have
\begin{align}
    & E_{0j}^0(c,\mu) = -2c^{-3}(\mu-c^{-2})\mathcal{F}(c,2j+1,2)+2c^{-3}(\mu-2c^{-2})j\mathcal{F}(c,2j-1,2) \nonumber \\
    & +(\mu-c^{-2})J_{2j+2}(c)+2c^{-5}j(j-1)\mathcal{F}(c,2j-3,2)+c^{-2}jJ_{2j}(c) \nonumber \\
    & = \mu\left[-2c^{-3}\mathcal{F}(c,2j+1,2)+2c^{-3}j\mathcal{F}(c,2j-1,2)+J_{2j+2}(c)\right]  \nonumber \\
    & + c^{-5}\left[2\mathcal{F}(c,2j+1,2)-4j\mathcal{F}(c,2j-1,2)-c^3J_{2j+2}(c)+2j(j-1)\mathcal{F}(c,2j-3,2)+c^3jJ_{2j}(c)\right] \nonumber \\
    & = c^{-5}j\left[-2\mathcal{F}(c,2j-1,2)+2(j-1)\mathcal{F}(c,2j-3,2)+c^3J_{2j}(c)\right] = 0. \label{eq:B-13}
\end{align}
We therefore obtain $D_{0j}^0(c,\mu)=E_{0j}^0(c,\mu)=0$, which, upon substitution into eq.\eqref{eq:A-1} and eq.\eqref{eq:A-6}, proves that $\left[\widetilde{\boldsymbol{C}}^0_{\text{T}}(c,\mu)\right]_{0,m_0} = \left[\widetilde{\boldsymbol{C}}^0_{\text{F}}(c,\mu)\right]_{0,m_0}=0$. Thus eq.\eqref{eq:B-1} is established. 

We next consider eq.\eqref{eq:B-2.1} and eq.\eqref{eq:B-2.2}, which describe the proportionality relations between the zeroth rows of the two $l=1$ projected matrices. These two relations are obviously equivalent and it is therefore sufficient to prove one of them. In this case, we have $i=m=0$ and $l=k(l)=1$. Following the same procedure as above, it is sufficient to establish the corresponding proportionality relation between the summation kernels $D_{0j}^1(c,\mu)$ and $E_{0j}^1(\frac{1}{c},\frac{1}{\mu})$ for every $j$. For $D_{0j}^1(c,\mu)$, applying the recurrence relations and simplifying the resulting expression gives
\begin{align}
    & D_{0j}^1(c,\mu) = \mu c^{2j+1}J_{2j+4}(c)-\frac{2}{3}c^{-4}\mathcal{F}(c,1,2j+4)-\frac{2}{3}c^{-1}\mathcal{G}(c,4,2j+1)\nonumber \\
    & +\frac{4}{3}(1-\mu)c^{-4}\mathcal{F}(c,1,2j+4)-\frac{2}{3}(1-\mu)c^{-1}\mathcal{G}(c,4,2j+1)+\frac{4}{5}c^{-6}\mathcal{F}(c,1,2j+6)\nonumber \\
    & +\frac{4}{5}c^{-1}\mathcal{G}(c,6,2j+1) \nonumber \\
    & = \frac{\mu + 1}{3}\left[c^{2j+1}J_{2j+4}(c)+2c^{-1}\mathcal{G}(c,4,2j+1)\right].
    \label{eq:B-14}
\end{align}
Similarly, the expression for $E_{0j}^1(1/c,1/\mu)$ is
\begin{align}
    & E_{0j}^{1}(\frac{1}{c},\frac{1}{\mu}) = 2j^2c^5\mathcal{F}(\frac{1}{c},2j-1,2) - \frac{c^3}{2}\mathcal{F}(\frac{1}{c},2j+1,0)-2c^3(\mu^{-1}-c^2)\mathcal{F}(\frac{1}{c},2j+3,2) \nonumber \\
    & +c^3(\mu^{-1}-2c^2)(2j+1)\mathcal{F}(\frac{1}{c},2j+1,2) + (\mu^{-1}-c^2)J_{2j+4}\left(\frac{1}{c}\right)+\frac{2j+1}{2}c^2J_{2j+2}\left(\frac{1}{c}\right).
    \label{eq:B-15}
\end{align}
Using eq.\eqref{eq:B-8} and eq.\eqref{eq:B-11}, we replace each $\mathcal{F}(1/c,A,B)$ in the above expression with $\mathcal{G}(c,B,A)$ and each $J_n(1/c)$ with $c^{n+1}J_n(c)$. Applying the recurrence relations once again yields
\begin{equation}
    E_{0j}^{1}(\frac{1}{c},\frac{1}{\mu}) = -\frac{c^4}{\mu}\frac{\mu + 1}{3}[c^{2j+1}J_{2j+4}(c)+2c^{-1}\mathcal{G}(c,4,2j+1)] = -\frac{c^4}{\mu}D_{0j}^1(c,\mu), 
    \label{eq:B-16}
\end{equation}
which gives the identical proportionality relation to eq.\eqref{eq:B-2.1}. This completes the proof of the $l=1$ zeroth-row relations.

Finally, we consider eq.~\eqref{eq:B-4.1} and eq.\eqref{eq:B-4.2}, which describe the proportionality relations between the first rows of the two $l=0$ projected matrices. As in the previous case, it is sufficient to prove one of these two equivalent relations. Here, $m=1$, $i=0,1$, and $l=k(l)=0$. The contribution from the $i=0$ terms has already been shown to vanish in the proof of eq.\eqref{eq:B-1} and therefore does not affect the proportionality relation. We only need to consider the case of $i=1$, for which the corresponding kernels $D_{1j}^0(c,\mu)$ and $E_{1j}^0(\frac{1}{c},\frac{1}{\mu})$ must satisfy the required relation for every $j$. Following the same procedure as in the proof of eq.\eqref{eq:B-2.1} yields
\begin{align}
    & D_{1j}^0(c,\mu) =  -\mu c^{2j}J_{2j+2}(c)+\frac{2}{3}c^{2j}J_{2j+4}(c)+\frac{4}{3}c^{-2}\mathcal{G}(c,4,2j+1), \label{eq:B-17.1} \\
    & E_{1j}^{0}(\frac{1}{c},\frac{1}{\mu}) = -\frac{c^5}{\mu}[-\mu c^{2j}J_{2j+2}(c)+\frac{2}{3}c^{2j}J_{2j+4}(c)+\frac{4}{3}c^{-2}\mathcal{G}(c,4,2j+1)] = -\frac{c^5}{\mu}D_{1j}^0(c,\mu), \label{eq:B-17.2}
\end{align}
which gives the same proportionality relation as in eq.\eqref{eq:B-4.1}. Thus, all the low-order row relations used in Section 3 have been established. As pointed out in ~\cite{Yamagishi_2022}, the low-order row relations derived above are precisely the matrix representations of the three collisional conservation properties of the full linearized collision operator, namely, particle number, parallel momentum, and energy conservation. Therefore, these row relations can be rigorously established mathematically, as demonstrated above, and also possess clear physical interpretations. 

The proofs of the corresponding low-order column relations follow analogous procedures, using the integral identities and recurrence relations in eq.\eqref{eq:B-8}$\sim$eq.\eqref{eq:B-11} to simplify the relevant summation kernels. Their detailed derivations are omitted for brevity. We now provide the explicit expressions for the three unequal-temperature residuals $R_m^0(c,\mu)$, $R_m^1(c,\mu)$, and $R_m^2(c,\mu)$ appearing in these column relations:
\begin{align}
    & R_m^0(c,\mu) = (\mu-c^{-2})\frac{2m!}{\Gamma\left(m+\frac{3}{2}\right)}\sum_{i=0}^m \Lambda_{mi}^0\cdot 2 Q_i(c), \label{eq:B-18.1} \\
    & R_m^1(c,\mu) =  (\mu-c^{-2})\frac{2m!}{\Gamma\left(m+\frac{5}{2}\right)}\sum_{i=0}^m \Lambda_{mi}^1\cdot (2i+3)Q_i(c), \label{eq:B-18.2} \\
    & R_m^2(c,\mu) = (\mu-c^{-2})\frac{2m!}{\Gamma\left(m+\frac{3}{2}\right)}\sum_{i=0}^m \Lambda_{mi}^0\cdot (-2i+3)Q_i(c). \label{eq:B-18.3}
\end{align}
Here, $\Lambda_{mi}^l$ are defined in eq.\eqref{eq:A-2}. It is evident that all three residuals are proportional to the unequal-temperature coefficient $(\mu-c^{-2})$. Moreover, they share the same summation kernel $Q_i(c)$ which is given by
\begin{equation}
    Q_i(c) = \frac{1}{2}J_{2i+2}(c)-c^{-3}\mathcal{F}(c,2i+1,2).
    \label{eq:B-19}
\end{equation}

\subsection*{B.3. Construction of the invariant-reduced evolution systems}

~~~~We now derive the exact reduction of the dynamical degrees of freedom associated with the collision invariants, namely, the particle numbers of both species, the total parallel momentum, and the total kinetic energy, from the full spectral evolution system eq.\eqref{eq:10.1}. This reduction is achieved through block decomposition and linear transformations, using the low-order row and column relations of the projected collision matrices established in Section B.1 and B.2.

\paragraph{Particle number reduction.}

We partition the $l = 0$ evolution equation by separating the $m = 0$ coefficient from the remaining Laguerre modes in eq.\eqref{eq:10.1} and eq.\eqref{eq:10.2}
\begin{align}
    & \frac{\partial \hat{\boldsymbol{f}}^0}{\partial t} = \boldsymbol{L}^0 \hat{\boldsymbol{f}}^0,  \label{eq:B-20.1}\\
    & \hat{\boldsymbol{f}}^0 = \begin{pmatrix} \hat{\boldsymbol{f}}_a^0 \\ \hat{\boldsymbol{f}}_b^0 \end{pmatrix}= \begin{pmatrix} \hat{f}_{a,00} \\ \hat{\boldsymbol{f}}_{a,0h} \\ \hat{f}_{b,00} \\ \hat{\boldsymbol{f}}_{b,0h} \end{pmatrix},\qquad \boldsymbol{L}^0 = \begin{bmatrix}
        \boldsymbol{L}_{aa}^0 & \boldsymbol{L}_{ab}^0 \\
        \boldsymbol{L}_{ba}^0 & \boldsymbol{L}_{bb}^0
    \end{bmatrix} = 
    \begin{bmatrix}
        (\boldsymbol{L}_{aa}^0)_{00} & (\boldsymbol{L}_{aa}^0)_{0h} & (\boldsymbol{L}_{ab}^0)_{00} & (\boldsymbol{L}_{ab}^0)_{0h} \\
        (\boldsymbol{L}_{aa}^0)_{h0} & (\boldsymbol{L}_{aa}^0)_{hh} & (\boldsymbol{L}_{ab}^0)_{h0} & (\boldsymbol{L}_{ab}^0)_{hh} \\
        (\boldsymbol{L}_{ba}^0)_{00} & (\boldsymbol{L}_{ba}^0)_{0h} & (\boldsymbol{L}_{bb}^0)_{00} & (\boldsymbol{L}_{bb}^0)_{0h} \\
        (\boldsymbol{L}_{ba}^0)_{h0} & (\boldsymbol{L}_{ba}^0)_{hh} & (\boldsymbol{L}_{bb}^0)_{h0} & (\boldsymbol{L}_{bb}^0)_{hh} \\
    \end{bmatrix},\label{eq:B-20.2} \\
    & h = (1,...,N_m). \label{eq:B-20.3}
\end{align}
Substituting the $l=0$ row and column relations eq.\eqref{eq:B-1} and eq.\eqref{eq:B-2} into eq.\eqref{eq:10.3}$\sim$eq.\eqref{eq:10.6} yields 
\begin{align}
    & (\boldsymbol{L}_{aa}^0)_{0m}  = (\boldsymbol{L}_{ab}^0)_{0m} = (\boldsymbol{L}_{ba}^0)_{0m} = (\boldsymbol{L}_{bb}^0)_{0m} = 0,\label{eq:B-21.1} \\
    & (\boldsymbol{L}_{aa}^0)_{m0}  = (\boldsymbol{L}_{ab}^0)_{m0} = \alpha_{ab}R_m^0(c,\mu), \qquad (\boldsymbol{L}_{ba}^0)_{m0} = (\boldsymbol{L}_{bb}^0)_{m0} = \alpha_{ba}R_m^0\left(\frac{1}{c},\frac{1}{\mu}\right),\label{eq:B-21.2} \\
    & m  = 0,...,N_m. \nonumber
\end{align}
Combining eq.\eqref{eq:B-21.1} with the blocked evolution equation eq.\eqref{eq:B-20.2} immediately gives the conservation of particle number, namely
\begin{equation}
    \frac{\partial \hat{f}_{a,00}}{\partial t} = \frac{\partial \hat{f}_{b,00}}{\partial t} = 0, \qquad \hat{f}_{a,00}(t)=\hat{f}_{a,00}(0),\qquad \hat{f}_{b,00}(t)=\hat{f}_{b,00}(0).
    \label{eq:B-22}
\end{equation}
Therefore, treating $\hat{f}_{s,00}$ as time-independent constants and combining eq.\eqref{eq:B-21.2}, the terms involving these coefficients can be explicitly separated from the linear part of the block system in eq.\eqref{eq:B-20.2}. This separation yields the particle-number-reduced evolution equations in eq.\eqref{eq:13.1} and eq.\eqref{eq:13.2}, where the specific expressions for $\bar{\boldsymbol{L}}^0$ and $\bar{\boldsymbol{r}}_N$ are given by 
\begin{equation}
    \bar{\boldsymbol{L}}^0 = \begin{bmatrix}
        (\boldsymbol{L}_{aa}^0)_{hh} & (\boldsymbol{L}_{ab}^0)_{hh} \\
        (\boldsymbol{L}_{ba}^0)_{hh} & (\boldsymbol{L}_{bb}^0)_{hh} \\
    \end{bmatrix}, \qquad \bar{\boldsymbol{r}}_N  = \begin{pmatrix}  \alpha_{ab}R_h^0(c,\mu) \\ \alpha_{ba}R_h^0(\frac{1}{c},\frac{1}{\mu}) \end{pmatrix} \propto(\mu - c^{-2}).
    \label{eq:B-23}
\end{equation}

\paragraph{Parallel momentum reduction.}

The $l=1$ spectral evolution system is partitioned in the same manner as in eq.\eqref{eq:B-20.2}, yielding
\begin{equation}
    \hat{\boldsymbol{f}}^1 = \begin{pmatrix} \hat{f}_{a,10} \\ \hat{\boldsymbol{f}}_{a,1h} \\ \hat{f}_{b,10} \\ \hat{\boldsymbol{f}}_{b,1h} \end{pmatrix},\qquad \boldsymbol{L}^1 = \begin{bmatrix}
        \boldsymbol{L}_{aa}^1 & \boldsymbol{L}_{ab}^1 \\
        \boldsymbol{L}_{ba}^1 & \boldsymbol{L}_{bb}^1
    \end{bmatrix} = 
    \begin{bmatrix}
        (\boldsymbol{L}_{aa}^1)_{00} & (\boldsymbol{L}_{aa}^1)_{0h} & (\boldsymbol{L}_{ab}^1)_{00} & (\boldsymbol{L}_{ab}^1)_{0h} \\
        (\boldsymbol{L}_{aa}^1)_{h0} & (\boldsymbol{L}_{aa}^1)_{hh} & (\boldsymbol{L}_{ab}^1)_{h0} & (\boldsymbol{L}_{ab}^1)_{hh} \\
        (\boldsymbol{L}_{ba}^1)_{00} & (\boldsymbol{L}_{ba}^1)_{0h} & (\boldsymbol{L}_{bb}^1)_{00} & (\boldsymbol{L}_{bb}^1)_{0h} \\
        (\boldsymbol{L}_{ba}^1)_{h0} & (\boldsymbol{L}_{ba}^1)_{hh} & (\boldsymbol{L}_{bb}^1)_{h0} & (\boldsymbol{L}_{bb}^1)_{hh} \\
    \end{bmatrix}.\label{eq:B-24} 
\end{equation}
Similarly, combining the $l=1$ identities of the collision matrices eq.\eqref{eq:B-2.1}$\sim$eq.\eqref{eq:B-3.2} with the definitions of $\boldsymbol{L}_{ss'}^1$ yields the corresponding relations of the four $l=1$ matrix blocks 
\begin{align}
    & c\mu n_{a0}(\boldsymbol{L}_{aa}^1)_{0m} + n_{b0} (\boldsymbol{L}_{ba}^1)_{0m}   = 0,\qquad c\mu n_{a0}(\boldsymbol{L}_{ab}^1)_{0m} + n_{b0} (\boldsymbol{L}_{bb}^1)_{0m}  = 0,\label{eq:B-25.1} \\
    & (\boldsymbol{L}_{aa}^1)_{m0} + c(\boldsymbol{L}_{ab}^1)_{m0}  = \alpha_{ab}R_m^1(c,\mu),\qquad(\boldsymbol{L}_{ba}^1)_{m0} + c(\boldsymbol{L}_{bb}^1)_{m0}  = c\alpha_{ba}R_m^1 \left(\frac{1}{c},\frac{1}{\mu}\right), \label{eq:B-25.2} \\
    &m = 0,...,N_m. \nonumber
\end{align}
Besides, the following linear transformation $\boldsymbol{S}$ and its inverse $\boldsymbol{S}^{-1}$ are introduced
\begin{equation}
    \boldsymbol{S} = \begin{bmatrix}
        c\mu n_{a0} & 0_{0h} & n_{b0} & 0_{0h} \\
        0_{h0} & \text{I}_{hh} & 0_{h0} & 0_{hh} \\
        -c &  0_{0h} & 1 & 0_{0h} \\
        0_{h0} & 0_{hh} & 0_{h0} & \text{I}_{hh} \\
    \end{bmatrix}, \qquad
    \boldsymbol{S}^{-1} = \begin{bmatrix}
        \frac{1}{c(\mu n_{a0}+n_{b0})} & 0_{0h} & \frac{-n_{b0}}{c(\mu n_{a0}+n_{b0})} & 0_{0h} \\
        0_{h0} & \text{I}_{hh} & 0_{h0} & 0_{hh} \\
        \frac{1}{\mu n_{a0}+n_{b0}} &  0_{0h} & \frac{\mu n_{a0}}{\mu n_{a0}+n_{b0}} & 0_{0h} \\
        0_{h0} & 0_{hh} & 0_{h0} & \text{I}_{hh} \\
    \end{bmatrix}.
    \label{eq:B-26}
\end{equation}
Applying $\boldsymbol{S}$ to the complete $l=1$ spectral coefficients $\hat{\boldsymbol{f}}^1$ gives
\begin{equation}
    \boldsymbol{S}\hat{\boldsymbol{f}}^1  = \begin{pmatrix} p \\ \hat{\boldsymbol{f}}_{a,1h} \\ \Delta u \\ \hat{\boldsymbol{f}}_{b,1h} \end{pmatrix} = \begin{pmatrix}
        p \\ \widetilde{\boldsymbol{f}}^1
    \end{pmatrix}, \qquad \widetilde{\boldsymbol{f}}^1 = \begin{pmatrix}
        \hat{\boldsymbol{f}}_{a,1h} \\ \Delta u \\ \hat{\boldsymbol{f}}_{b,1h}
    \end{pmatrix},\label{eq:B-27} 
\end{equation}
with the conserved parallel momentum coordinate $p$ and the evolving relative flow coordinate $\Delta u$ given by eq.\eqref{eq:14.1} and eq.\eqref{eq:14.2}, respectively. Therefore, the transformed $l=1$ spectral evolution equation can be written as
\begin{align}
    &\frac{\partial}{\partial t} \begin{pmatrix} p \\ \widetilde{\boldsymbol{f}}^1 \end{pmatrix}  = \boldsymbol{S} \boldsymbol{L}^1 \boldsymbol{S}^{-1}\begin{pmatrix} p \\ \widetilde{\boldsymbol{f}}^1 \end{pmatrix}  = \begin{bmatrix}
        0 & \textbf{0} \\
        \widetilde{\boldsymbol{r}}_p &  \widetilde{\boldsymbol{L}}^1 \\
    \end{bmatrix}
    \begin{pmatrix}
        p \\ \widetilde{\boldsymbol{f}}^1
    \end{pmatrix},
    \label{eq:B-28.1} \\
    & \widetilde{\boldsymbol{r}}_p = \frac{1}{\mu n_{a0}+n_{b0}} \begin{pmatrix} \frac{1}{c}\alpha_{ab}R_h^1(c,\mu) \\ \alpha_{ba}R_0^1(\frac{1}{c},\frac{1}{\mu})-\alpha_{ab}R_0^1(c,\mu) \\ \alpha_{ba}R_h^1(\frac{1}{c},\frac{1}{\mu}) \end{pmatrix} \propto(\mu-c^{-2}), \label{eq:B-28.2} \\
    & \widetilde{\boldsymbol{L}}^1 = \begin{bmatrix}
          (\boldsymbol{L}_{aa}^1)_{hh} & (\boldsymbol{L}_{ab}^1)_{h0}-\frac{n_{b0}}{c(\mu n_{a0}+n_{b0})}\alpha_{ab}R_h^1(c,\mu) & (\boldsymbol{L}_{ab}^1)_{hh} \\
         \frac{\mu n_{a0}+n_{b0}}{\mu n_{a0}}(\boldsymbol{L}_{ba}^1)_{0h} & \frac{\mu n_{a0}+n_{b0}}{\mu n_{a0}}(\boldsymbol{L}_{bb}^1)_{00} - \frac{n_{b0}}{\mu n_{a0}}\alpha_{ba}R_0^1(\frac{1}{c},\frac{1}{\mu}) &  \frac{\mu n_{a0}+n_{b0}}{\mu n_{a0}}(\boldsymbol{L}_{bb}^1)_{0h} \\
         (\boldsymbol{L}_{ba}^1)_{hh} & (\boldsymbol{L}_{bb}^1)_{h0}-\frac{n_{b0}}{\mu n_{a0}+n_{b0}}\alpha_{ba}R_h^1(\frac{1}{c},\frac{1}{\mu}) & (\boldsymbol{L}_{bb}^1)_{hh}
    \end{bmatrix}. \label{eq:B-28.3}
\end{align}
The block structure of the similarity transformation $\boldsymbol{S} \boldsymbol{L}^1 \boldsymbol{S}^{-1}$ in eq.\eqref{eq:B-28.1} follows from the row and column identities in eq.\eqref{eq:B-25.1} and \eqref{eq:B-25.2}, respectively. The former ensures a vanishing 0th row, which immediately gives $\partial p/\partial t =0$ and $p(t) = p(0) = \mathscr{P}_0$, while the latter determines the explicit expressions for $\widetilde{\boldsymbol{r}}_p$ and $\widetilde{\boldsymbol{L}}^1$. Therefore, eliminating $p$ from the dynamical variables yields the final form of the reduced $l=1$ evolution equation given by eq.\eqref{eq:16}, with $\widetilde{\boldsymbol{r}}_p$ and $\widetilde{\boldsymbol{L}}^1$ denoted by eq.\eqref{eq:B-28.2} and eq.\eqref{eq:B-28.3}, respectively. 

The original time-dependent $(1,0)$ spectral coefficients $\hat{f}_{s,10}(t)$ can be reconstructed exactly from the inverse transformation $\boldsymbol{S}^{-1}$ in eq.\eqref{eq:B-26}. Using $p(t) = p(0)=\mathscr{P}_0$, their relations to the dynamically evolved relative parallel flow variable $\Delta u(t)$ are
\begin{equation}
    \hat{f}_{a,10}(t)  = \frac{\mathscr{P}_0 - n_{b0}\Delta u(t)}{c(\mu n_{a0}+n_{b0})}, \qquad    \hat{f}_{b,10}(t)  = \frac{\mathscr{P}_0 + \mu n_{a0}\Delta u(t)}{\mu n_{a0}+n_{b0}}. \label{eq:B-29}
\end{equation}

\paragraph{Energy reduction.}

After particle number reduction, we further partition the remaining $l = 0$ spectral coefficients $\bar{\boldsymbol{f}}^0$ by separating the $m=1$ mode, and eq.\eqref{eq:13.1} is therefore rewritten as 
\begin{align}
    & \bar{\boldsymbol{f}}^0 = \begin{pmatrix} \hat{f}_{a,01} \\ \hat{\boldsymbol{f}}_{a,0q} \\ \hat{f}_{b,01} \\ \hat{\boldsymbol{f}}_{b,0q} \end{pmatrix}, \qquad \bar{\boldsymbol{L}}^0 = \begin{bmatrix}
        (\boldsymbol{L}_{aa}^0)_{11} & (\boldsymbol{L}_{aa}^0)_{1q} & (\boldsymbol{L}_{ab}^0)_{11} & (\boldsymbol{L}_{ab}^0)_{1q} \\
        (\boldsymbol{L}_{aa}^0)_{q1} & (\boldsymbol{L}_{aa}^0)_{qq} & (\boldsymbol{L}_{ab}^0)_{q1} & (\boldsymbol{L}_{ab}^0)_{qq} \\
        (\boldsymbol{L}_{ba}^0)_{11} & (\boldsymbol{L}_{ba}^0)_{1q} & (\boldsymbol{L}_{bb}^0)_{11} & (\boldsymbol{L}_{bb}^0)_{1q} \\
        (\boldsymbol{L}_{ba}^0)_{q1} & (\boldsymbol{L}_{ba}^0)_{qq} & (\boldsymbol{L}_{bb}^0)_{q1} & (\boldsymbol{L}_{bb}^0)_{qq} \\
    \end{bmatrix},\label{eq:B-30.1} \\
    &\bar{\boldsymbol{r}}_N = \begin{pmatrix}  \alpha_{ab}R_1^0(c,\mu) \\ \alpha_{ab}R_q^0(c,\mu) \\ \alpha_{ba}R_1^0(\frac{1}{c},\frac{1}{\mu}) \\ \alpha_{ba}R_q^0(\frac{1}{c},\frac{1}{\mu})\end{pmatrix}, \qquad q  = (2,...,N_m). \label{eq:B-30.2}
\end{align}
The low-order properties of the four $l=0$ blocks are further examined from the corresponding relations of the collision matrices in eq.\eqref{eq:B-4.1}$\sim$eq.\eqref{eq:B-5.2}
\begin{align}
    & c^2\mu n_{a0} (\boldsymbol{L}_{aa}^0)_{1m} + n_{b0} (\boldsymbol{L}_{ba}^0)_{1m}  = 0, \qquad c^2\mu n_{a0} (\boldsymbol{L}_{ab}^0)_{1m} + n_{b0} (\boldsymbol{L}_{bb}^0)_{1m}  = 0, \label{eq:B-31.1} \\
    & (\boldsymbol{L}_{aa}^0)_{m1} + (\boldsymbol{L}_{ab}^0)_{m1} = \alpha_{ab}R_m^2(c,\mu),\qquad (\boldsymbol{L}_{ba}^0)_{m1} + (\boldsymbol{L}_{bb}^0)_{m1} = \alpha_{ba}R_m^2\left(\frac{1}{c},\frac{1}{\mu}\right),\label{eq:B-31.2} \\
    & m = 1,...,N_m.\nonumber
\end{align}
The following linear transformation $\boldsymbol{U}$ and its inverse $\boldsymbol{U}^{-1}$ are introduced
\begin{equation}
    \boldsymbol{U} = \begin{bmatrix}
        c^2\mu n_{a0} & 0_{1q} & n_{b0} & 0_{1q} \\
        0_{q1} & \text{I}_{qq} & 0_{q1} & 0_{qq} \\
        -1 &  0_{1q} & 1 & 0_{1q} \\
        0_{q1} & 0_{qq} & 0_{q1} & \text{I}_{qq} \\
    \end{bmatrix}, \qquad
    \boldsymbol{U}^{-1} = \begin{bmatrix}
        \frac{1}{c^2 \mu n_{a0}+n_{b0}} & 0_{1q} & -\frac{n_{b0}}{c^2 \mu n_{a0}+n_{b0}} & 0_{1q} \\
        0_{q1} & \text{I}_{qq} & 0_{q1} & 0_{qq} \\
        \frac{1}{c^2 \mu n_{a0}+n_{b0}} &  0_{1q} & \frac{c^2 \mu n_{a0}}{c^2 \mu n_{a0}+n_{b0}} & 0_{1q} \\
        0_{q1} & 0_{qq} & 0_{q1} & \text{I}_{qq} \\
    \end{bmatrix}.
    \label{eq:B-32}
\end{equation}
Applying $\boldsymbol{U}$ to the remaining $l=0$ spectral coefficients $\bar{\boldsymbol{f}}^0$ yields
\begin{equation}
    \boldsymbol{U} \bar{\boldsymbol{f}}^0 = \begin{pmatrix} W \\ \hat{\boldsymbol{f}}_{a,0q} \\ \Delta T \\ \hat{\boldsymbol{f}}_{b,0q} \end{pmatrix} = \begin{pmatrix} W \\ \widetilde{\boldsymbol{f}}^0 \end{pmatrix}, \qquad \widetilde{\boldsymbol{f}}^0 = \begin{pmatrix} \hat{\boldsymbol{f}}_{a,0q} \\ \Delta T \\ \hat{\boldsymbol{f}}_{b,0q} \end{pmatrix}, \label{eq:B-33}
\end{equation}
where the conserved total energy coordinate $W$ and the relative temperature coordinate $\Delta T$ are given by eq.\eqref{eq:18.1} and eq.\eqref{eq:18.2}. The transformed $l=0$ spectral evolution is then obtained
\begin{align}
    &\frac{\partial}{\partial t} \begin{pmatrix} W \\ \widetilde{\boldsymbol{f}}^0 \end{pmatrix}  = \boldsymbol{U}\bar{\boldsymbol{L}}^0 \boldsymbol{U}^{-1}\begin{pmatrix} W \\ \widetilde{\boldsymbol{f}}^0 \end{pmatrix} + \mathscr{N}_0 \boldsymbol{U}\bar{\boldsymbol{r}}_N = \begin{bmatrix}
        0 & \textbf{0} \\
        \widetilde{\boldsymbol{r}}_W &   \widetilde{\boldsymbol{L}}^0   \\
    \end{bmatrix}
    \begin{pmatrix} W \\ \widetilde{\boldsymbol{f}}^0 \end{pmatrix} + \mathscr{N}_0 \begin{pmatrix} 0 \\  \widetilde{\boldsymbol{r}}_N \end{pmatrix},
    \label{eq:B-34.1} \\ 
    & \widetilde{\boldsymbol{r}}_N = \begin{pmatrix} \alpha_{ab} R_q^0(c,\mu) \\ -\alpha_{ab} R_1^0(c,\mu) + \alpha_{ba}R_1^0(\frac{1}{c},\frac{1}{\mu}) \\ \alpha_{ba}R_q^0(\frac{1}{c},\frac{1}{\mu}) \end{pmatrix} \propto(\mu-c^{-2}), \label{eq:B-34.2} \\
    & \widetilde{\boldsymbol{r}}_W = \frac{1}{c^2\mu n_{a0}+n_{b0}} \begin{pmatrix} \alpha_{ab}R_q^2(c,\mu) \\ -\alpha_{ab}R_1^2(c,\mu)+\alpha_{ba}R_1^2(\frac{1}{c},\frac{1}{\mu}) \\ \alpha_{ba}R_q^2(\frac{1}{c},\frac{1}{\mu})  \end{pmatrix}\propto(\mu-c^{-2}), \label{eq:B-34.3} \\
    & \widetilde{\boldsymbol{L}}^0 = \begin{bmatrix}
        (\boldsymbol{L}_{aa}^0)_{qq} & (\boldsymbol{L}_{ab}^0)_{q1}-\frac{n_{b0}}{c^2\mu n_{a0}+n_{b0}}\alpha_{ab}R_q^2(c,\mu) & (\boldsymbol{L}_{ab}^0)_{qq} \\
        \frac{c^2\mu n_{a0}+n_{b0}}{c^2\mu n_{a0}}(\boldsymbol{L}_{ba}^0)_{1q} & \frac{c^2\mu n_{a0}+n_{b0}}{c^2\mu n_{a0}}(\boldsymbol{L}_{bb}^0)_{11} - \frac{n_{b0}}{c^2\mu n_{a0}}\alpha_{ba}R_1^2(\frac{1}{c},\frac{1}{\mu}) &  \frac{c^2\mu n_{a0}+n_{b0}}{c^2\mu n_{a0}}(\boldsymbol{L}_{bb}^0)_{1q} \\
        (\boldsymbol{L}_{ba}^0)_{qq} & (\boldsymbol{L}_{bb}^0)_{q1}-\frac{n_{b0}}{c^2\mu n_{a0}+n_{b0}}\alpha_{ba}R_q^2(\frac{1}{c},\frac{1}{\mu}) & (\boldsymbol{L}_{bb}^0)_{qq}
    \end{bmatrix}. \label{eq:B-34.4}
\end{align}
The first row of $\boldsymbol{U}\bar{\boldsymbol{L}}^0 \boldsymbol{U}^{-1}$ and the first component of $\boldsymbol{U}\bar{\boldsymbol{r}}_N$ vanish by virtue of eq.\eqref{eq:B-31.1} and eq.\eqref{eq:B-6}, which implies that $\partial W/\partial t = 0$ and $W(t)=W(0)=\mathscr{W}_0$. The column identities in eq.\eqref{eq:B-31.2} yield the explicit expressions for $\widetilde{\boldsymbol{r}}_W$ and $\widetilde{\boldsymbol{L}}^0$, while $\widetilde{\boldsymbol{r}}_N$ follows from the remaining components of $\boldsymbol{U}\bar{\boldsymbol{r}}_N$. Therefore, removing $W$ from the dynamical variables yields the final form of the reduced $l=0$ evolution equation given by eq.\eqref{eq:20}, with $\widetilde{\boldsymbol{r}}_N$, $\widetilde{\boldsymbol{r}}_W$ and $\widetilde{\boldsymbol{L}}^0$ denoted by eq.\eqref{eq:B-34.2}, eq.\eqref{eq:B-34.3} and eq.\eqref{eq:B-34.4}, respectively. 

Similarly, the original time-dependent $(0,1)$ spectral coefficients $\hat{f}_{s,01}(t)$ can be reconstructed exactly from the inverse transformation $\boldsymbol{U}^{-1}$ in eq.\eqref{eq:B-32}
\begin{equation}
    \hat{f}_{a,01}(t)  = \frac{\mathscr{W}_0 - n_{b0}\Delta T(t)}{c^2\mu n_{a0}+n_{b0}}, \qquad \hat{f}_{b,01}(t)  = \frac{\mathscr{W}_0 + c^2\mu n_{a0}\Delta T(t)}{c^2\mu n_{a0}+n_{b0}}. \label{eq:B-35}
\end{equation}

\section*{Appendix C. Proof of the spectral property of the reduced evolution matrices in the equal-temperature case}

\renewcommand{\theHequation}{\theequation}
\setcounter{equation}{0}
\renewcommand{\theequation}{C\arabic{equation}}

~~~~At the end of Section 3, we noted that, when the two species possess the same background temperature, i.e., $T_{a0}=T_{b0}=T$, all eigenvalues of the reduced spectral evolution matrices are real and strictly negative. In this appendix, a brief proof is presented for this property.

We first combine the perturbations of the two species into a column vector
\begin{equation}
    \boldsymbol{f}=
        \begin{pmatrix}
        f_{a}\\
        f_{b}
        \end{pmatrix}.
    \label{eq:C-1}
\end{equation}
The full linearized collision operator is still denoted by $C^{\text{L}}$, and the collision-only evolution equation can therefore be written as
\begin{equation}
    \frac{\partial \boldsymbol{f}}{\partial t} = C^{\text{L}} \boldsymbol{f}.
    \label{eq:C-2}
\end{equation}
We define the inner product $\langle,\rangle$ as
\begin{equation}
    \langle \boldsymbol{f},\boldsymbol{g}\rangle = \int \left(\frac{f_a g_a}{F_{a0}}+\frac{f_b g_b}{F_{b0}}\right)\text{d}^3v.
    \label{eq:C-3}
\end{equation}
As shown in \cite{Sugama_2009}, $C^{\text{L}}$ is self-adjoint and negative semidefinite with respect to the above inner product in the equal-temperature case, namely,
\begin{align}
    & \langle \boldsymbol{f},C^{\text{L}}\boldsymbol{g}\rangle = \langle C^{\text{L}}\boldsymbol{f},\boldsymbol{g}\rangle, \label{eq:C-4} \\
    & \langle \boldsymbol{f},C^{\text{L}}\boldsymbol{f}\rangle \leq 0. \label{eq:C-5}
\end{align}
Consider a set of orthogonal basis functions $(\boldsymbol{\Phi}_i)_{i=1}^{N}$ with respect to the above inner product. In this work, these basis are given by the Legendre-Laguerre polynomials. The perturbations $\boldsymbol{f}$ can then be expanded as
\begin{equation}
    \boldsymbol{f} = \sum_{i=1}^N \hat{f}_i \boldsymbol{\Phi}_i,
    \label{eq:C-6}
\end{equation}
where $\hat{f}_i$ are the expansion coefficients, namely the spectral coefficients in this work. We further define the Gram matrix $\boldsymbol{G}$ and the projected collision matrix $\boldsymbol{K}$ associated with $(\boldsymbol{\Phi}_i)_{i=1}^{N}$ as
\begin{align}
    & G_{ij} = \langle \boldsymbol{\Phi}_i, \boldsymbol{\Phi}_j \rangle, \label{eq:C-7} \\
    & K_{ij} = \langle \boldsymbol{\Phi}_i, C^{\text{L}}\boldsymbol{\Phi}_j \rangle, i,j=1,...,N.\label{eq:C-8}
\end{align}
Obviously, $\boldsymbol{G}$ is a real symmetric positive definite matrix. According to eq.\eqref{eq:C-4} and eq.\eqref{eq:C-5}, $\boldsymbol{K}$ is a real symmetric negative semidefinite matrix. Applying the Galerkin projection to eq.\eqref{eq:C-2} yields the evolution equation for the expansion coefficients, which is equivalent to the spectral evolution equation considered in this work
\begin{equation}
    \frac{\partial \hat{\boldsymbol{f}}}{\partial t} = \boldsymbol{L}\cdot \hat{\boldsymbol{f}}, \qquad L=\boldsymbol{G}^{-1}\boldsymbol{K},\qquad \hat{\boldsymbol{f}} = (\hat{f_1},...,\hat{f_N})^{\text{T}}.
    \label{eq:C-9}
\end{equation}
Now we introduce a new matrix $\boldsymbol{L}'$ defined by
\begin{equation}
    \boldsymbol{L}'= \boldsymbol{G}^{\frac{1}{2}}\boldsymbol{L}\boldsymbol{G}^{-\frac{1}{2}} = \boldsymbol{G}^{-\frac{1}{2}}\boldsymbol{K}\boldsymbol{G}^{-\frac{1}{2}}. 
    \label{eq:C-10}
\end{equation}
It follows that
\begin{align}
    & (\boldsymbol{L}')^\text{T} = (\boldsymbol{G}^{-\frac{1}{2}}\boldsymbol{K}\boldsymbol{G}^{-\frac{1}{2}})^\text{T} = \boldsymbol{G}^{-\frac{1}{2}}\boldsymbol{K}^\text{T}\boldsymbol{G}^{-\frac{1}{2}} = \boldsymbol{L}',\label{eq:C-11} \\
    & \hat{\boldsymbol{f}}^\text{T} \boldsymbol{L}' \hat{\boldsymbol{f}} = (\boldsymbol{G}^{-\frac{1}{2}}\hat{\boldsymbol{f}})^\text{T}\boldsymbol{K}(\boldsymbol{G}^{-\frac{1}{2}}\hat{\boldsymbol{f}}) \leq 0.\label{eq:C-12}
\end{align}
Thus, $\boldsymbol{L}'$ is a real symmetric matrix, and all its eigenvalues are non-positive real numbers. Since $\boldsymbol{L}'$ is similar to $\boldsymbol{L}$, they possess the same eigenvalues. Therefore, all eigenvalues of the unreduced evolution matrix $\boldsymbol{L}$ are also non-positive real numbers.

We now consider the effect of the collision invariant reduction on the eigenvalues of the evolution matrices. The null space of $\boldsymbol{L}$ consists of the spectral representations of the perturbations associated with the collision invariants. For the Legendre-Laguerre expansion considered in this work, these zero modes correspond to the particle number perturbations and the total energy perturbation in the $l=0$ system, and the total parallel momentum perturbation in the $l=1$ system, as we have denoted in Section 3. Let $\mathcal{V}$ denote the coefficient space generated by $(\boldsymbol{\Phi}_i)_{i=1}^{N}$, and define the remaining relaxation subspace $\mathcal{V}_{\text{rel}}$ as the orthogonal complement of $\ker(L)$, then the two subspaces are invariant under $\boldsymbol{L}$ and satisfy
\begin{equation}
    \mathcal{V}
    =\ker(L)\oplus\mathcal{V}_{\text{rel}}, \qquad
    \boldsymbol{L}\sim 0_{\ker(L)}\oplus\widetilde{\boldsymbol{L}},
    \label{eq:C-13}
\end{equation}
where $\widetilde{\boldsymbol{L}}$ represents the evolution of the remaining relaxation degrees of freedom. Thus, the collision invariant reduction performed in Section 3 amounts to removing the zero modes associated with the collision invariants. Moreover, according to the equality condition of the linearized H theorem given by \cite{Sugama_2009}, the quadratic form in eq.~\eqref{eq:C-5} vanishes if and only if the perturbations are associated with the collision invariants. Consequently, it is strictly negative for any nonzero mode in $\mathcal{V}_{\text{rel}}$. Therefore, $\widetilde{\boldsymbol{L}}$ is negative definite, and all its eigenvalues are strictly negative real numbers.

\nocite{*}

\printbibliography

\end{document}